\documentclass[aps,prl,reprint,superscriptaddress,nofootinbib,longbibliography]{revtex4-2}

\usepackage{amsmath,amssymb,amsthm}
\usepackage{bm,bbm}
\usepackage{physics,braket}
\usepackage{xcolor,graphicx}
\usepackage[colorlinks=true,linkcolor=blue!55!black,citecolor=blue!55!black,
            urlcolor=blue!55!black]{hyperref}

\theoremstyle{definition}
\newtheorem{theorem}{Theorem}
\newtheorem{proposition}[theorem]{Proposition}
\newtheorem{lemma}[theorem]{Lemma}

\newcommand{\Zn}{\mathbb{Z}_n}
\newcommand{\Zt}{\mathbb{Z}_2}
\newcommand{\id}{\mathbbm{1}}
\newcommand{\tz}{\tilde{0}}
\newcommand\pket[1]{\ensuremath{\mathinner{\lvert{\textstyle#1})}}}

\newcommand{\SM}{Supplemental Material~\cite{Supplemental}}

\makeatletter
\def\SM@map#1{\SM@i#1M-\@nil{#1}}
\def\SM@i#1M-#2\@nil#3{\if\relax\detokenize{#1}\relax
  \expandafter\@firstoftwo\else\expandafter\@secondoftwo\fi
  {\SM@strip#3\@nil}{#3}}
\def\SM@strip M-#1\@nil{#1}
\newcommand{\SMref}[2]{
  \edef\SM@key{\SM@map{#2}}%
  \expandafter#1\expandafter{\SM@key}}
\makeatother

\newcommand{\SMtocoff}{\let\SMcontentsline\contentsline
  \renewcommand{\contentsline}[4]{}}
\newcommand{\SMtocon}{\let\contentsline\SMcontentsline}

\begin{document}

\title{Lattice surgery for ground-state preparation of Abelian lattice gauge theories}

\author{Mahn-Soo Choi}
\email{choims@korea.ac.kr}
\affiliation{Department of Physics, Korea University, Seoul 02841, Republic of Korea}
\date{\today}

\begin{abstract}
We show that in $\Zn$ lattice gauge theories gauge-invariant states of
separate blocks can be merged by lattice surgery without violating the
Gauss law and at constant depth: links across the seam are inserted with
zero electric flux, new plaquettes are measured, and the outcomes are
removed by one-qudit gates. Numerically, the fidelity of the merged state
with the ground state decays only with the seam length (area law), not the
block size, as expected for a gapped system. The merge thus provides a
route to preparing ground states of large lattices from those of smaller
blocks.
\end{abstract}

\maketitle

The preparation of the ground state of a lattice gauge
theory~\cite{Kogut75a,Kogut79a} on a quantum processor becomes harder as
the lattice grows: the number of circuit parameters to be optimized grows
with the volume, and in the deconfined phase, which is topologically
ordered, a local unitary circuit acting on a product state requires a
depth that grows at least linearly with the lateral size~\cite{Bravyi06a}. The gauge symmetry
adds a difficulty of its own: the physical states, which satisfy the Gauss
law, span an exponentially small fraction of the Hilbert space of the
links, and a generic circuit leaves this sector.
Divide-and-conquer strategies address the growth with size by solving
blocks of the lattice separately and joining them afterward. The deep variational
quantum eigensolver~\cite{Fujii22a}, for instance, compresses each block
into a small basis and solves an effective Hamiltonian for the couplings
between the blocks. The Gauss law, however, obstructs such strategies as
well: the physical sector is not a tensor product over the blocks, because the Gauss-law constraints at the cut act on links of both
blocks. A reduced-basis method therefore has to label the block states by
the electric flux through every cut link, and the number of labels grows
exponentially with the length of the cut.

In this work we show that, for the gauge group $\Zn$, two
gauge-invariant block states can be joined without leaving the physical
sector, by the operation known as lattice surgery in the surface
code~\cite{Horsman12a,Vuillot19a}. The surface code is the $\Zt$ gauge
theory at vanishing electric coupling~\cite{Kitaev03a}, and its qudit
version the $\Zn$ theory~\cite{Bullock07a}; in the gauge theory, however,
only the vertex operators are constraints (Gauss law), whereas the
plaquette operators appear in the Hamiltonian. In the merge the links
across the seam between the blocks are inserted in the state of zero
electric flux, the new
plaquettes are measured, and the outcomes are removed by a single layer of
one-qudit gates. The Gauss law holds at every stage, and the quantum depth
is constant. The merged state serves as the reference state of a
variational circuit of gauge-invariant gates. Its fidelity with the ground
state decays only with the length of the seam, whereas that of a
standard fixed-point reference state, the ground state at vanishing or at infinite
coupling, decays with the size of the whole lattice.

Lattice surgery has been generalized to qudit surface
codes~\cite{Cowtan22a}, and toric-code patches have been glued by
measurement and feedforward~\cite{Chen24a}, in both cases for code states,
that is, at vanishing electric coupling. Separately prepared domains of
SU(3) plaquette chains~\cite{Ciavarella22a} and of toric-code patches in a
field~\cite{Dragoi26a} have been joined by variational unitary gates,
without a measurement-based merge. Circuits optimized on small lattices
have been extended to large ones by means of the finite correlation
length~\cite{Farrell24a}, and measurement-assisted duality maps realize
the dynamics in a gauge-invariant manner~\cite{Sukeno24a}.

\paragraph{\texorpdfstring{$\Zn$}{Zn} gauge theory in \texorpdfstring{$2+1$}{2+1} dimensions}
Every link $l$ of a square lattice carries an $n$-level system (qudit)
with basis $\ket{m}_l$, $m\in\Zn$. With $\omega=e^{2\pi i/n}$, the clock
and shift operators are defined by
$Z_l\ket{m}_l = \omega^{m}\ket{m}_l$ and $X_l\ket{m}_l = \ket{m+1}_l$,
respectively, with addition modulo $n$. They are unitary and obey
\begin{equation}
  Z_lX_l = \omega\,X_lZ_l .
  \label{eq:weyl}
\end{equation}
The eigenstates of $X_l$ are
\begin{equation}
  \ket{\tilde{e}}_l = \frac{1}{\sqrt{n}}\sum_{m\in\Zn}\omega^{em}\ket{m}_l,
  \label{eq:fluxstate}
\end{equation}
with $X_l\ket{\tilde{e}}_l=\omega^{-e}\ket{\tilde{e}}_l$. We call $e\in\Zn$
the electric flux on the link; the operator $Z_l$ raises it by one unit,
$Z_l\ket{\tilde{e}}_l=\ket{\widetilde{e+1}}_l$.

Every link has a reference orientation, along the positive horizontal or
vertical direction, to which $X_l$, $Z_l$ and the electric flux $e_l$
refer. The link $l$ oriented from the vertex $u$ to
the vertex $v$ is also denoted by the ordered pair $(u,v)$, with
$Z_l=Z_{u,v}$ and $X_l=X_{u,v}$. For the reversed pair we set
$Z_{v,u}=Z_{u,v}^{\dagger}$, $X_{v,u}=X_{u,v}^{\dagger}$ and
$e_{v,u}=-e_{u,v}$.

The vertex operator at $v$ is the product of the shift operators on the
links emanating from $v$,
\begin{equation}
  G_v = X_{v,v+\hat{1}}\, X_{v,v+\hat{2}}\,
  X_{v,v-\hat{1}}\,X_{v,v-\hat{2}},
  \label{eq:gauss}
\end{equation}
where $\hat{1}$ and $\hat{2}$ are the unit vectors in the horizontal and
the vertical direction. On an eigenstate of the electric flux it takes the
value $\omega^{-(\operatorname{div} e)_v}$, where $(\operatorname{div} e)_v$ is the
electric flux leaving $v$ minus that entering $v$. Physical states satisfy
the Gauss law,
\begin{math}
  G_v\ket{\psi} = \ket{\psi}
\end{math}
for all $v$,
which states that the electric flux is conserved modulo $n$ at every
vertex. At a boundary vertex the factors of absent links are omitted.

The plaquette operator is the product of the link variables around a
plaquette in the counterclockwise sense,
\begin{equation}
  B_{p} = Z_{v,v+\hat{1}}\,Z_{v+\hat{1},v+\hat{1}+\hat{2}}\,
  Z_{v+\hat{1}+\hat{2},v+\hat{2}}\,Z_{v+\hat{2},v},
  \label{eq:plaq}
\end{equation}
where $p$ denotes the plaquette, identified with its center, and $v$ is
its lower-left corner. Its eigenvalues are $\omega^{\beta}$, and
$\beta\in\Zn$ is the magnetic flux through the plaquette. The plaquette
and the shift operators are gauge invariant~\cite{Kogut75a,Kogut79a},
\begin{equation}
  [G_v,B_p] = [G_v,X_l] = 0
  \label{eq:commute}
\end{equation}
for all $v$, $p$ and $l$.

On a link, $X_l$ shifts the basis states $\ket{m}_l$, and its eigenstates
are their Fourier transforms, labeled by the electric flux. The plaquette
operators have the same structure in the physical sector. Consider a
rectangular lattice with \emph{open boundaries}. In the basis of electric flux
the conditions $G_v=\id$ select the configurations with
$\operatorname{div} e=0$. Assign a variable $m_p\in\Zn$ to every plaquette and
the value zero to the outside, and let the electric flux $e_l$ on a link $l$ be the
difference $m_p-m_q$ on its two sides $p$ and $q$, with the sign chosen such
that $m_p$ counts the electric flux circulating counterclockwise around
$p$. The resulting configuration $\{e_l\}$ is divergence-free, and the
map $\{m_p\}\mapsto\{e_l\}$ is a bijection onto the divergence-free
configurations.

\begin{lemma}[Dual basis]
\label{lem:dual}
The states
\begin{equation}
\pket{\{m_p\}}
\equiv \bigotimes_p\pket{m_p}_p
:= \bigotimes_l\ket{\widetilde{e_l}}_l,
\label{eq:dualproduct}
\end{equation}
with one $m_p\in\Zn$ per plaquette,
form an orthonormal basis of the physical sector.
\end{lemma}

The proofs of the lemmas and propositions are given in Sec.~\ref{sec:proofs} of the
\SM. We call $\pket{\{m_p\}}$ the \emph{dual basis} and $m_p$ the \emph{dual
variable} of the plaquette. The plaquette systems of Eq.~\eqref{eq:dualproduct}
are distinct from the links, and the map between the two is nonlocal. A
state can therefore be a product over the plaquettes and entangled over
the links.

Since $Z_l$ raises the electric flux, the operator $B_p$ adds one unit of
electric flux circulating counterclockwise around $p$,
\begin{equation}
  B_p\pket{m}_p = \pket{m+1}_p ,
  \label{eq:dualshift}
\end{equation}
and leaves the other dual variables unchanged, whereas $X_l$ is diagonal.
The eigenstates of $B_p$ are the Fourier transforms of the dual basis
states,
\begin{equation}
  \pket{\tilde\beta}_p
  := \frac{1}{\sqrt{n}}\sum_{m\in\Zn}\omega^{-\beta m}\pket{m}_p,
  \label{eq:fluxvsdual}
\end{equation}
with $B_p\pket{\tilde\beta}_p=\omega^{\beta}\pket{\tilde\beta}_p$. The
dual variable $m_p$ and the magnetic flux $\beta_p$ of a plaquette are
thus conjugate variables.

The Hamiltonian is~\cite{Wegner71a,Kogut75a,Kogut79a}
\begin{equation}
  H = -\sum_{p}\bigl(B_p + B_p^{\dagger}\bigr)
      - \lambda\sum_{l}\bigl(X_l + X_l^{\dagger}\bigr),
  \label{eq:ham}
\end{equation}
where the first term is the magnetic and the second the electric energy.
For $\lambda>\lambda_c$ loops of electric flux are small and rare
(confined phase). For $\lambda\to\infty$ the ground state is the
product state $\bigotimes_l\ket{\tz}_l$ of zero electric flux, which in
the dual basis is the product state $\bigotimes_p\pket{0}_p$ of zero dual
variables. For $\lambda<\lambda_c$ loops of electric flux proliferate at
all scales (deconfined phase). At $\lambda=0$ the ground state satisfies
$B_p=\id$ and $G_v=\id$ for all $p$ and $v$, and is thus the stabilizer
state of the $\Zn$ surface code~\cite{Kitaev03a,Bullock07a}.

\begin{lemma}[Uniqueness at $\lambda=0$]
\label{lem:unique}
On a rectangular lattice with open boundaries there is exactly one state
$\ket{\Omega}$ with $G_v=\id$ for all vertices and $B_p=\id$ for all
plaquettes,
\begin{equation}
  \ket{\Omega} := n^{-N_p/2}\sum_{\{m_p\}}\pket{\{m_p\}} = \bigotimes_p\pket{\tilde 0}_p ,
  \label{eq:loopgas}
\end{equation}
where $N_p$ is the number of plaquettes.
\end{lemma}

The state~\eqref{eq:loopgas} is the equal-weight superposition of all closed
configurations of electric flux; in the dual basis every plaquette is in
the state $\pket{\tilde 0}_p$ of zero magnetic flux. The critical coupling
depends on $n$: $\lambda_c\approx0.33$ for
$n=2$~\cite{Blote02a,Linsel24a} and for $n=4$~\cite{Wu25a}, and
$\lambda_c\approx0.38$ for $n=3$~\cite{Wu25a}, whereas an earlier
study~\cite{Robaina21a} corresponds to $\lambda_c\approx0.45$.

\begin{figure}[t]
\centering
\includegraphics{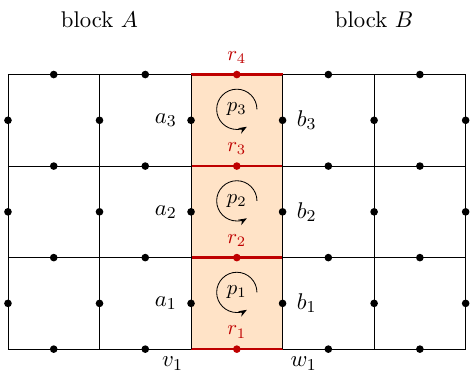}
\caption{The merge for $L=4$. Dots mark the qudits, one on every link.
Red links are the rungs $r_j$, and shaded squares are the seam plaquettes
$p_j$ with the plaquette operators $B_j$; the circular arrows give the
sense of $B_j$.}
\label{fig:merge}
\end{figure}

\paragraph{Lattice surgery}
The blocks $A$ and $B$ are rectangular lattices with $L$ rows. The
rightmost vertices of $A$ are $v_1,\dots,v_L$ and the leftmost vertices
of $B$ are $w_1,\dots,w_L$, with $w_j=v_j+\hat{1}$. The merged lattice
contains in addition the $L$ horizontal links $r_j=(v_j,w_j)$, which we
call \emph{rungs}. The vertical boundary links are $a_j=(v_j,v_{j+1})$ and
$b_j=(w_j,w_{j+1})$ for $j=1,\dots,L-1$ (Fig.~\ref{fig:merge}).

Before the merge the blocks are separate lattices, and their boundary
vertex operators are truncated. Let $\ket{\psi_A}$ and $\ket{\psi_B}$ be
arbitrary physical states of the two blocks. They need not be ground
states or eigenstates of any plaquette operator.

\begin{proposition}[Seam insertion]
\label{prop:insert}
The product state
\begin{equation}
  \ket{\Psi_{\mathrm{ele}}} = \ket{\psi_A}\otimes
                 \bigotimes_{j=1}^{L}\ket{\tz}_{r_j}\otimes\ket{\psi_B}
  \label{eq:Psi0}
\end{equation}
satisfies the Gauss law of the merged lattice at every vertex. We call it
the \emph{electrically merged state}.
\end{proposition}

The merged lattice has $L-1$ new plaquettes, the seam plaquettes $p_j$
between the rungs $r_j$ and $r_{j+1}$, with the plaquette operators
\begin{equation}
  B_j := B_{p_j} = Z_{r_j}\,Z_{b_j}\,Z^{\dagger}_{r_{j+1}}\,Z^{\dagger}_{a_j}.
  \label{eq:seamplaq}
\end{equation}
The $B_j$ commute with each other, with every vertex operator, and with
every plaquette operator of the blocks. The projector onto the eigenvalue
$\omega^{\beta}$ of $B_j$ is
\begin{equation}
  P_j(\beta) = \frac{1}{n}\sum_{k\in\Zn}\omega^{-\beta k}\,B_j^{k}.
  \label{eq:proj}
\end{equation}
A measurement of all seam plaquettes on $\ket{\Psi_{\mathrm{ele}}}$ gives
a string of outcomes $\beta=(\beta_1,\dots,\beta_{L-1})$ with probability
$p(\beta)$ and the state
\begin{equation}
  \ket{\Psi_\beta} = \frac{1}{\sqrt{p(\beta)}}\prod_{j=1}^{L-1}P_j(\beta_j)\ket{\Psi_{\mathrm{ele}}}.
  \label{eq:Psibeta}
\end{equation}
A nonzero $\beta_j$ is a magnetic vortex on the plaquette $p_j$. It costs
magnetic energy but violates no Gauss law.

\begin{proposition}[Outcome statistics]
\label{prop:stat}
For arbitrary block states the outcomes are independent and uniform,
$p(\beta) = n^{-(L-1)}$.
\end{proposition}

Among the outcomes, $\beta=0$ is the desired one: for blocks in their
ground states it has the highest fidelity with the ground state of the
merged lattice at every $\lambda$ (Sec.~\ref{sec:zeroflux} of the \SM). Any other outcome
can be converted into it. The shift $X_{r_j}$ on a rung commutes with
every vertex operator. By
Eq.~\eqref{eq:weyl} it raises the magnetic flux of the plaquette $p_j$ by
one unit and lowers that of $p_{j-1}$ by one unit, and thus transports
magnetic flux along the seam.

\begin{proposition}[Correction]
\label{prop:correct}
For an outcome $\beta$ define
\begin{equation}
  c_j = -\sum_{i=j}^{L-1}\beta_i \pmod{n}
  \label{eq:cj}
\end{equation}
for $j=1,\dots,L$, so that $c_L=0$, and the correction
\begin{equation}
  U_\beta = \prod_{j=1}^{L}X_{r_j}^{\,c_j}.
  \label{eq:Ubeta}
\end{equation}
Then the corrected state
$U_\beta\ket{\Psi_\beta} = \ket{\Psi_{\mathrm{mag}}}$ does not depend on
the outcome, where
\begin{equation}
  \ket{\Psi_{\mathrm{mag}}} = n^{(L-1)/2}\prod_{j=1}^{L-1}P_j(0)\ket{\Psi_{\mathrm{ele}}}.
  \label{eq:merged}
\end{equation}
The state $\ket{\Psi_{\mathrm{mag}}}$ satisfies the Gauss law at every
vertex and $B_j=\id$ on every seam plaquette. We call it the
\emph{magnetically merged state}.
\end{proposition}

The quantum part of the correction is a single layer of one-qudit gates;
only the classical sum~\eqref{eq:cj} is nonlocal. Measurement and
correction together implement a deterministic map, which superposes with
equal weights all insertions of loops of electric flux around the seam
plaquettes.
The inverse operation, a measurement of the electric flux on the
rungs, leaves the blocks in one of the $n^{L-1}$ sectors of boundary
electric flux that a reduced-basis method would have to enumerate
(Sec.~\ref{sec:split} of the \SM).

\begin{proposition}[Exactness at $\lambda=0$]
\label{prop:exact}
Let $\ket{\psi_A}$ and $\ket{\psi_B}$ be the $\lambda=0$ ground states of
the blocks. Then $\ket{\Psi_{\mathrm{mag}}}$ is the $\lambda=0$ ground
state of the merged lattice, that is, the state $\ket{\Omega}$ of
Eq.~\eqref{eq:loopgas}.
\end{proposition}

The merge thus yields one of two physical states that differ only on the
seam: $\ket{\Psi_{\mathrm{ele}}}$ has zero electric flux on every rung and
requires no measurement, and $\ket{\Psi_{\mathrm{mag}}}$ has zero magnetic
flux on every seam plaquette. The former is a product over the links of
the two blocks and the rungs. The latter is entangled over the links but
is a product over the plaquette systems of Eq.~\eqref{eq:dualproduct},
with the blocks and the seam plaquettes as factors. One of the two serves
as the reference state of the variational step,
\begin{equation}
  \ket{\Psi_{\mathrm{ref}}} =
  \begin{cases}
    \ket{\Psi_{\mathrm{ele}}}, & \lambda\gg \lambda_c \quad\text{(confined phase)},\\
    \ket{\Psi_{\mathrm{mag}}}, & \lambda\ll \lambda_c \quad\text{(deconfined phase)}.
  \end{cases}
  \label{eq:ref}
\end{equation}
The seam of $\ket{\Psi_{\mathrm{ele}}}$ is exact for $\lambda\to\infty$,
and that of $\ket{\Psi_{\mathrm{mag}}}$ at $\lambda=0$. Optionally, a weak
measurement of the seam plaquettes with the same correction interpolates
between the two states, again at constant depth, and improves the fidelity
in the confined phase and near the transition (Secs.~\ref{sec:tilted} and \ref{sec:weak} of the
\SM).

For $\Zt$ the merge consists solely of Pauli measurements and Pauli gates
and is the lattice-surgery merge of surface codes mediated by stabilizers
of $Z$ type~\cite{Horsman12a}. The complementary merge, which measures the
vertex operators at the seam, is unsuitable here, since an outcome $-1$ is
a static charge and the state leaves the physical sector (Sec.~\ref{sec:Z2} of the
\SM).

The quality of the reference state is measured by the merging fidelity
\begin{equation}
  F = \bigl|\langle\Omega_{AB}|\Psi_{\mathrm{ref}}\rangle\bigr|^{2},
  \label{eq:fidelity}
\end{equation}
where $\ket{\Omega_{AB}}$ is the ground state of the merged lattice and
the blocks of $\ket{\Psi_{\mathrm{ref}}}$ are in their ground states at
the same coupling. Density-matrix renormalization-group calculations for
$\Zt$ and $\mathbb{Z}_3$ with seams of up to six plaquettes (Sec.~\ref{sec:fidelity} of
the \SM) show that $F$ obeys an area law in the seam length and does not
depend on the block size: the deviation of the merged reference state from
the ground state is localized around the seam. On these finite lattices
the merged state of higher fidelity changes from
$\ket{\Psi_{\mathrm{mag}}}$ to $\ket{\Psi_{\mathrm{ele}}}$ between
$\lambda=0.35$ and $0.4$ for both groups. Near the transition $F$ shows
no decay with the block size, in contrast to the power-law decay
(orthogonality catastrophe) of the bipartite fidelity of critical
chains~\cite{Dubail11a,Park26a}; the strips studied are, however, gapped
by their finite width, so that the critical behavior is not resolved. For
comparison, we also examined
the fixed-point reference states, the ground states at $\lambda\to\infty$
and at $\lambda=0$ on the whole lattice: the state
$\bigotimes_l\ket{\tz}_l$ of zero electric flux, suited to the confined phase,
and the state $\ket{\Omega}$ of zero magnetic flux,
Eq.~\eqref{eq:loopgas}, suited to the deconfined phase. Their fidelity
decays with the size of the whole lattice (volume law).

\paragraph{Parametrized quantum circuits}
The merge supplies a physical reference state. For finite $\lambda$,
however, the electric term does not commute with the seam plaquettes, and
the blocks deviate from the target within a correlation length of the
seam. The reference state therefore has to be refined on the merged
lattice. We propose to build the refining circuit variationally from two
types of sublayer. For a set $\mathcal{L}$ of links and a set $\mathcal{P}$ of plaquettes,
\begin{align}
  U_E(\phi;\mathcal{L}) &= \prod_{l\in\mathcal{L}}
  \exp\!\bigl[-i\phi_{l}\bigl(X_l+X_l^{\dagger}\bigr)\bigr],
  \label{eq:sublayerE}\\
  U_B(\theta;\mathcal{P}) &= \prod_{p\in\mathcal{P}}
  \exp\!\bigl[-i\theta_{p}\bigl(B_p+B_p^{\dagger}\bigr)\bigr],
  \label{eq:sublayerB}
\end{align}
where every gate has its own angle. The key point is that the generators
commute with all vertex operators, Eq.~\eqref{eq:commute}, so that the
variational state remains physical for any values of the angles. This
construction is one particular choice. Other gauge-equivariant gate
sets~\cite{Azad26a,Sun23a,Mazzola21a,Lamm19a} (see Ref.~\cite{Meyer23a}
for global symmetries) or a penalty term for the Gauss
law~\cite{Cheng24a} can be used instead; which choice is sufficiently
expressive, trainable and robust against
noise~\cite{Halimeh20a,Rajput23a} is an open
issue~\cite{Mazzola21a,Yamanaka26a}.
The sublayer that acts first
must not be diagonal on the reference state, which fixes the order within
a layer,
\begin{equation}
  W(\theta,\phi;\mathcal{L},\mathcal{P}) =
  \begin{cases}
    U_E(\phi;\mathcal{L})\,U_B(\theta;\mathcal{P}) & \text{for } \ket{\Psi_{\mathrm{ele}}},\\[2pt]
    U_B(\theta;\mathcal{P})\,U_E(\phi;\mathcal{L}) & \text{for } \ket{\Psi_{\mathrm{mag}}}.
  \end{cases}
  \label{eq:layer}
\end{equation}
A \emph{full layer} $W_k$ is the layer~\eqref{eq:layer} on all links and
all plaquettes of the merged lattice. The variational state consists of
$K$ full layers on the merged reference state,
\begin{equation}
  \ket{\Psi(\theta,\phi)} = W_K\cdots W_1\ket{\Psi_{\mathrm{ref}}},
  \label{eq:vqestate}
\end{equation}
and the angles minimize the energy. In addition, the full layers can be preceded by a layer restricted to the seam,
which is effective at low depth (Sec.~\ref{sec:vqenum} of the \SM).

In the confined phase the target is close to a product state, and the
electrically merged state with few layers suffices. In the deconfined
phase the loops of electric flux of the two blocks have to be fused across
the seam. The magnetic merge achieves this at constant depth, whereas a
local unitary circuit on $\ket{\Psi_{\mathrm{ele}}}$ cannot: a Wilson loop
that crosses the seam at two distant rungs has vanishing expectation value
in $\ket{\Psi_{\mathrm{ele}}}$ and a finite one in the target, and $K$
layers change such an operator only within a distance of order $K$ of the
seam.

\paragraph{Numerical demonstration}
We compare the variational states obtained by
applying the same circuit, Eq.~\eqref{eq:vqestate}, to the merged and to
the fixed-point reference state. In the merged reference state the blocks are
in their exact ground states; the fixed-point reference state is the state of
zero electric flux or the state of zero magnetic flux on the whole
lattice. For each, the electric or the magnetic type of lower infidelity
is shown. The comparison at equal $K$ thus isolates the contribution of the
merge. The circuits are simulated exactly in the dual basis, and the
angles are optimized by a quasi-Newton method~\cite{Byrd95a,Zhu97a}
limited to $200$ iterations.

\begin{figure}[t]
\centering
\includegraphics{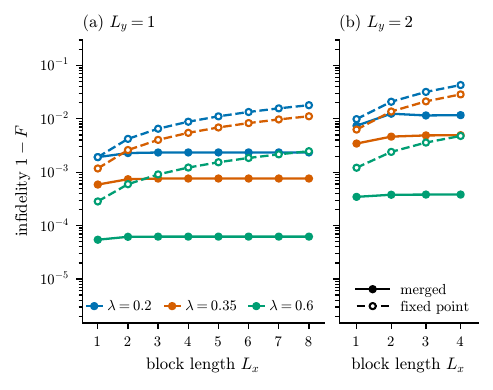}
\caption{Infidelity $1-F$ with the exact ground state for $\Zt$ on
$(2L_x+1)\times L_y$ plaquettes against the block length $L_x$, with one
full layer ($K=1$) on the merged reference state (filled symbols, solid
lines) and on the fixed-point reference state (open symbols, dashed lines),
for seam lengths (a) $L_y=1$ and (b) $L_y=2$.}
\label{fig:vqemain}
\end{figure}

Figure~\ref{fig:vqemain} shows the infidelity for the $\Zt$ gauge
theory at fixed seam length and increasing block length $L_x$; the full
results and analyses for $\Zt$ and $\mathbb{Z}_3$ are
given in Sec.~\ref{sec:vqenum} of the \SM. Since the merging fidelity depends on the
seam length only (area law), the merged reference state gains most when
long blocks are joined along a short seam.
With one full layer the infidelity of the merged state is independent of $L_x$ for
$L_x\ge3$, whereas that of the fixed-point state grows linearly with $L_x$:
the error of the fixed-point state is extensive, and that of the merged state is localized at
the seam. On the largest lattices the infidelity of the merged state is
lower by a factor of $7.7$, $15$ and $40$ for $L_y=1$, and of $3.7$, $5.8$
and $12$ for $L_y=2$, at $\lambda=0.2$, $0.35$ and $0.6$, respectively.
For $K=2$ and $3$ the merged reference state retains a lower infidelity
from $L_x=3$ on (Sec.~\ref{sec:vqenum} of the \SM).
These comparisons do not include the preparation of the blocks.

\paragraph{Generalization and discussion}
So far we have considered the pure gauge theory in $2+1$ dimensions with
open boundaries. The merge extends, with qualifications, to periodic
boundaries, to higher dimensions and to fermionic matter. With periodic
boundaries along the seam the seam plaquettes also measure the relative
Wilson loop of the blocks, and its outcome is removed by shifts inside one
block (Sec.~\ref{sec:periodic} of the \SM). In $d\ge3$ space dimensions the outcomes obey a Bianchi identity,
which ensures a single-layer correction whenever the boundary layers of
the blocks carry no magnetic flux, as at $\lambda=0$; otherwise the
magnetic merge is approximate (Sec.~\ref{sec:higher}). With fermionic matter
both merged states remain physical, but the magnetically merged state is no longer exact at
$\lambda=0$: its fidelity obeys an area law for gapped fermions and can
vanish for gapless ones (Sec.~\ref{sec:matter}).

The construction relies on the Abelian structure of the gauge group.
Proposition~\ref{prop:insert} has an analogue for any gauge group, since a
seam link in the trivial representation is gauge invariant. The
correction, in contrast, uses the fact that the magnetic fluxes of $\Zn$
add, so that any outcome is removed by a deterministic shift. For a
non-Abelian group the outcome of a plaquette measurement is a conjugacy
class, magnetic fluxes fuse with several possible results, and no
single-layer correction of this kind exists. The construction holds for
every $n$; in the limit $n\to\infty$, which approaches the $U(1)$ theory,
the magnetic merge becomes approximate once the electric flux is
truncated.

\addtocontents{toc}{\protect\SMtocoff}
\begin{acknowledgments}
This work was supported by the National Research Foundation of Korea
(Grants No.~RS-2023-NR068116, No.~2023R1A2C1005588,
No.~RS-2024-00432563, and No.~RS-2024-00404854) and by the Korea
Institute for Advanced Study (KIAS) through its Visiting Scholar
program.
\end{acknowledgments}

\bibliography{References}

\clearpage
\onecolumngrid
\addtocontents{toc}{\protect\SMtocon}
\setcounter{secnumdepth}{3}
\NewCommandCopy\SMrefOrig\ref
\RenewDocumentCommand\ref{s m}{%
  \IfBooleanTF{#1}{\SMref{\SMrefOrig*}{#2}}{\SMref{\SMrefOrig}{#2}}}
\begin{center}
  \textbf{\large Supplemental Material: \\
  Lattice surgery for ground-state preparation of Abelian lattice gauge theories}
\end{center}

\theoremstyle{definition}
\newcommand{\restatedname}{}
\newtheorem*{restated}{\restatedname}
\newenvironment{restate}[2]%
  {\renewcommand{\restatedname}{#1~\ref{#2}}\begin{restated}}%
  {\end{restated}}
\newcommand{\hmu}{\hat{\mu}}
\newcommand{\hnu}{\hat{\nu}}
\newcommand{\loopC}{\mathcal{C}}
\newcommand\ketvacuum{\ket{\text{\textvisiblespace}}}

\setcounter{section}{0}
\setcounter{equation}{0}
\setcounter{figure}{0}
\setcounter{table}{0}
\setcounter{theorem}{0}
\renewcommand{\thesection}{S\arabic{section}}
\renewcommand{\theequation}{S\arabic{equation}}
\renewcommand{\thefigure}{S\arabic{figure}}
\renewcommand{\thetable}{S\arabic{table}}
\renewcommand{\thetheorem}{S\arabic{theorem}}
\renewcommand{\theHsection}{S\arabic{section}}
\renewcommand{\theHequation}{S\arabic{equation}}
\renewcommand{\theHfigure}{S\arabic{figure}}
\renewcommand{\theHtable}{S\arabic{table}}
\renewcommand{\theHtheorem}{S\arabic{theorem}}

\tableofcontents

\newpage
Equations, figures, lemmas and propositions of the main text are cited by their
numbers there, without the prefix S. The notation is that of the main
text: $r_j$ denotes the rungs, $a_j$ and $b_j$ the boundary links of the
blocks $A$ and $B$, $B_j$ the plaquette operator of the seam plaquette
$p_j$, and $\ket{\Psi_{\mathrm{ele}}}$ and $\ket{\Psi_{\mathrm{mag}}}$ the
electrically and the magnetically merged state.

\section{Lemmas, propositions and proofs}
\label{sec:proofs}

\begin{figure}[t]
\centering
\includegraphics{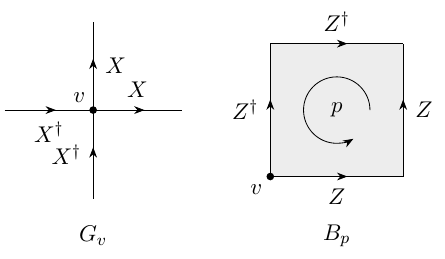}
\caption{Conventions for the vertex operator (left) and the plaquette
operator (right). Arrows give the reference orientation of the links. The
vertex $v$ is the lower-left corner of the plaquette $p$.}
\label{fig:conventions}
\end{figure}

This section restates the lemmas and propositions of the main text, with
their numbers there, and gives their proofs. It also contains related
results: the duality to a clock model, the splitting, the merge by weak
measurement, and the optimality of zero magnetic flux on the seam. The
proofs use the relation
\begin{equation}
  X_l^{\dagger}Z_lX_l = \omega\,Z_l ,
  \label{eq:conjZ}
\end{equation}
which follows from Eq.~\eqref{M-eq:weyl}. The reference orientation of
the links and the conventions for the vertex operator,
Eq.~\eqref{M-eq:gauss}, and for the plaquette operator,
Eq.~\eqref{M-eq:plaq}, are illustrated in Fig.~\ref{fig:conventions}.

\subsection{Dual basis and duality}
\label{sec:dualbasis}

\begin{restate}{Lemma}{M-lem:dual}[Dual basis]
The states $\pket{\{m_p\}}$ of Eq.~\eqref{M-eq:dualproduct}, with one
$m_p\in\Zn$ per plaquette, form an orthonormal basis of the physical
sector.
\end{restate}

\begin{proof}
The states $\pket{\{m_p\}}$ are orthonormal if the map
$\{m_p\}\mapsto\{e_l\}$ is injective. It is, because two sets of dual
variables with the same $\{e_l\}$ differ by an amount that is equal on
neighboring plaquettes and zero next to the boundary. The number of
divergence-free configurations is $n^{N_l-(N_v-1)}$, where $N_l$ and $N_v$
are the numbers of links and vertices and the $-1$ accounts for the
relation $\prod_v G_v=\id$. For a rectangle this equals $n^{N_p}$, with
$N_p$ the number of plaquettes, so that the map is a bijection.
\end{proof}

\begin{restate}{Lemma}{M-lem:unique}[Uniqueness at $\lambda=0$]
On a rectangular lattice with open boundaries there is exactly one state
$\ket{\Omega}$ with $G_v=\id$ for all vertices and $B_p=\id$ for all
plaquettes. It is the equal-weight superposition of the dual basis states,
Eq.~\eqref{M-eq:loopgas}.
\end{restate}

\begin{proof}
By Lemma~\ref{M-lem:dual} the conditions $G_v=\id$ select the span of the
states $\pket{\{m_p\}}$ of the dual basis, and by Eq.~\eqref{M-eq:dualshift} the
operator $B_p$ shifts $m_p$ by one unit. The conditions $B_p=\id$
therefore force equal amplitudes for all $\{m_p\}$, which gives
Eq.~\eqref{M-eq:loopgas}.
\end{proof}

The Hamiltonian~\eqref{M-eq:ham} takes a simple form in the dual basis, in
which the physical sector is the tensor product of one
$n$-level system per plaquette, Eq.~\eqref{M-eq:dualproduct}. Regard the
dual variable of each plaquette $p$ as an $n$-state clock (a qudit) with
the operators $T_p\pket{m}_p=\omega^{m}\pket{m}_p$ and
$S_p\pket{m}_p=\pket{m+1}_p$. These are local operators on the qudit of the
plaquette $p$, whereas $B_p$ is a product of four link operators and $X_l$
acts on a link; the two sets act on different Hilbert spaces. They are
related by the identification
$\pket{\{m_p\}}\equiv\bigotimes_p\pket{m_p}_p$ of
Eq.~\eqref{M-eq:dualproduct}, under which the gauge-invariant operators of
the links are represented by operators of the qudits. By
Eq.~\eqref{M-eq:dualshift}, $B_p$ is represented by $S_p$, and the terms
of the Hamiltonian are represented as
\begin{align}
  B_p+B_p^{\dagger} &\;\longrightarrow\; S_p+S_p^{\dagger}, \label{eq:dualB}\\
  X_l+X_l^{\dagger} &\;\longrightarrow\;
  2\cos\!\Bigl[\frac{2\pi}{n}\,(m_p-m_q)\Bigr]
  = T_p^{\dagger}T_q + T_q^{\dagger}T_p ,
  \label{eq:dualX}
\end{align}
where $p$ and $q$ are the two plaquettes that share the link $l$. A
boundary link $l$ belongs to one plaquette $p(l)$ only; then $m_q=0$, and
$T_q$ is replaced by the identity. In the physical sector the
Hamiltonian~\eqref{M-eq:ham} is therefore represented by
\begin{equation}
  H_{\mathrm{clock}} = -\sum_{p}\bigl(S_p + S_p^{\dagger}\bigr)
      - \lambda\sum_{\langle pq\rangle}
        \bigl(T_p^{\dagger}T_q + T_q^{\dagger}T_p\bigr)
      - \lambda\sum_{l\in\partial}
        \bigl(T_{p(l)} + T_{p(l)}^{\dagger}\bigr),
  \label{eq:dualham}
\end{equation}
where $\langle pq\rangle$ runs over the pairs of plaquettes that share a
link and $\partial$ is the set of boundary links. This is an $n$-state
clock model on the plaquettes with nearest-neighbor couplings and a field
on the boundary~\cite{Wegner71a,Kogut79a}. The magnetic term is the
transverse field of the clock model and the electric term its coupling.

\subsection{Merging}

\begin{restate}{Proposition}{M-prop:insert}[Seam insertion]
For arbitrary physical states $\ket{\psi_A}$ and $\ket{\psi_B}$ of the
blocks, the product state $\ket{\Psi_{\mathrm{ele}}}$ of
Eq.~\eqref{M-eq:Psi0}, with all rungs in the state $\ket{\tz}$ of zero
electric flux, satisfies the Gauss law of the merged lattice at every
vertex.
\end{restate}

\begin{proof}
The rung $r_j$ is oriented away from $v_j$ and toward $w_j$. The vertex
operators of the merged lattice are therefore
\begin{align}
  G_{v_j} &= G^{A}_{v_j}\,X_{r_j}, \label{eq:Gv}\\
  G_{w_j} &= G^{B}_{w_j}\,X^{\dagger}_{r_j}, \label{eq:Gw}
\end{align}
where $G^{A}_{v_j}$ and $G^{B}_{w_j}$ are the truncated vertex operators of
the separate blocks. Both factors act as the identity on
$\ket{\Psi_{\mathrm{ele}}}$. All other vertex operators are unchanged.
\end{proof}

In the dual basis the electrically merged state reads
\begin{equation}
  \ket{\Psi_{\mathrm{ele}}} =
  \ket{\psi_A}\otimes\pket{0}^{\otimes(L-1)}\otimes\ket{\psi_B} ,
  \label{eq:eleRefDual}
\end{equation}
since zero electric flux on the rungs sets the dual variables of the seam
plaquettes to zero.

\begin{restate}{Proposition}{M-prop:stat}[Outcome statistics]
For arbitrary block states, the outcomes
$\beta=(\beta_1,\dots,\beta_{L-1})$ of the measurement of the seam
plaquettes on $\ket{\Psi_{\mathrm{ele}}}$ are independent and uniform,
$p(\beta)=n^{-(L-1)}$.
\end{restate}

\begin{proof}
Consider the characteristic function
\begin{equation}
  \chi(k) = \bra{\Psi_{\mathrm{ele}}}\prod_{j=1}^{L-1}B_j^{k_j}\ket{\Psi_{\mathrm{ele}}},
  \qquad k\in\Zn^{L-1}.
\end{equation}
The rung $r_i$ appears as $Z$ in $B_i$ and as $Z^{\dagger}$ in $B_{i-1}$.
By Eq.~\eqref{eq:conjZ},
\begin{equation}
  X^{\dagger}_{r_i}\Bigl(\prod_j B_j^{k_j}\Bigr)X_{r_i}
  = \omega^{k_i-k_{i-1}}\prod_j B_j^{k_j},
  \label{eq:conjprod}
\end{equation}
with $k_0=k_L=0$. Since
$X_{r_i}\ket{\Psi_{\mathrm{ele}}}=\ket{\Psi_{\mathrm{ele}}}$, it follows
that $\chi(k)=\omega^{k_i-k_{i-1}}\chi(k)$ for every $i=1,\dots,L$. Hence
$\chi(k)=0$ unless $k_i=k_{i-1}$ for all $i$, which with $k_0=0$ means
$k=0$. Expanding the projectors~\eqref{M-eq:proj} gives
$p(\beta)=n^{-(L-1)}\sum_k\omega^{-\beta\cdot k}\chi(k)=n^{-(L-1)}$.
\end{proof}

\begin{restate}{Proposition}{M-prop:correct}[Correction]
For an outcome $\beta$ let $c_j=-\sum_{i=j}^{L-1}\beta_i \pmod{n}$ for
$j=1,\dots,L$, so that $c_L=0$, Eq.~\eqref{M-eq:cj}, and
$U_\beta=\prod_{j=1}^{L}X_{r_j}^{\,c_j}$, Eq.~\eqref{M-eq:Ubeta}. Then the
corrected state $U_\beta\ket{\Psi_\beta}=\ket{\Psi_{\mathrm{mag}}}$ does
not depend on the outcome and is the normalized projection of
$\ket{\Psi_{\mathrm{ele}}}$ onto $B_j=\id$ for all $j$,
Eq.~\eqref{M-eq:merged}. It satisfies the Gauss law at every vertex and
$B_j=\id$ on every seam plaquette.
\end{restate}

\begin{proof}
From Eq.~\eqref{eq:conjZ},
$U_\beta B_j U_\beta^{\dagger}=\omega^{c_{j+1}-c_j}B_j$, and therefore
\begin{equation}
  U_\beta\,P_j(\beta_j)\,U_\beta^{\dagger} = P_j(\beta_j+c_j-c_{j+1}).
\end{equation}
The choice~\eqref{M-eq:cj} gives $\beta_j+c_j-c_{j+1}=0$. Since $U_\beta$
acts on the rungs only and
$X_{r_j}\ket{\Psi_{\mathrm{ele}}}=\ket{\Psi_{\mathrm{ele}}}$, one has
$U_\beta\ket{\Psi_{\mathrm{ele}}}=\ket{\Psi_{\mathrm{ele}}}$, and
Eq.~\eqref{M-eq:merged} follows with the normalization from
Proposition~\ref{M-prop:stat}. Gauge invariance holds because the $P_j$
and $U_\beta$ commute with all $G_v$.
\end{proof}

The choice $c_L=0$ entails no loss of generality. The product of the
vertex operators over all vertices of the block $A$ in the merged lattice
is
\begin{equation}
  \prod_{v\in A}G_v = \prod_{j=1}^{L}X_{r_j},
  \label{eq:globalshift}
\end{equation}
because every link within the block is outgoing at one vertex and incoming
at another. A common shift of all $c_j$ therefore acts trivially on
physical states.

Expanding the projectors in Eq.~\eqref{M-eq:merged} gives
\begin{equation}
  \ket{\Psi_{\mathrm{mag}}} = n^{-(L-1)/2}\sum_{k\in\Zn^{L-1}}\;
  \prod_{j=1}^{L-1}B_j^{k_j}\ket{\Psi_{\mathrm{ele}}},
  \label{eq:mergedsum}
\end{equation}
the equal-weight superposition of all insertions of loops of electric flux
around the seam plaquettes. Since $B_j$ shifts the dual variable of the
seam plaquette $p_j$, Eq.~\eqref{M-eq:dualshift}, the magnetically merged
state reads in the dual basis
\begin{equation}
  \ket{\Psi_{\mathrm{mag}}} =
  \ket{\psi_A}\otimes\pket{\tilde 0}^{\otimes(L-1)}\otimes\ket{\psi_B} .
  \label{eq:magRefDual}
\end{equation}

\begin{restate}{Proposition}{M-prop:exact}[Exactness at $\lambda=0$]
Let $\ket{\psi_A}$ and $\ket{\psi_B}$ be the $\lambda=0$ ground states of
the blocks. Then $\ket{\Psi_{\mathrm{mag}}}$ is the $\lambda=0$ ground
state of the merged lattice, that is, the state $\ket{\Omega}$ of
Eq.~\eqref{M-eq:loopgas}.
\end{restate}

\begin{proof}
The projectors $P_j(0)$ commute with the plaquette operators of the
blocks, so that these remain equal to $\id$. Together with
Proposition~\ref{M-prop:correct}, all plaquette and vertex operators of
the merged lattice act as the identity on $\ket{\Psi_{\mathrm{mag}}}$. By
Lemma~\ref{M-lem:unique} this state is unique.
\end{proof}

The statement can also be read off from Eq.~\eqref{eq:mergedsum}. In
$\ket{\Psi_{\mathrm{ele}}}$ the dual variables of the blocks are in the
equal-weight superposition~\eqref{M-eq:loopgas} and those of the seam are
zero, since the rungs carry no electric flux. The operator $B_j^{k_j}$
shifts the dual variable of the seam plaquette $p_j$ by $k_j$ units, and
the sum over $k$ extends the equal-weight superposition to the seam.

\subsection{Splitting}
\label{sec:split}

The inverse of the merge measures the electric flux on the rungs. The
outcome on the rung $r_j$ is the electric flux $e_j$ from $A$ to $B$, and
Eq.~\eqref{eq:globalshift} enforces
\begin{equation}
  \sum_{j=1}^{L}e_j = 0 \pmod{n}.
  \label{eq:neutral}
\end{equation}
After the rungs are discarded, Eqs.~\eqref{eq:Gv} and~\eqref{eq:Gw} show
that the blocks are left with $G^{A}_{v_j}=\omega^{e_j}$ and
$G^{B}_{w_j}=\omega^{-e_j}$. The electric flux through the seam thus
appears as static charges on the boundaries of the blocks, $-e_j$ at $v_j$
and $+e_j$ at $w_j$. These are the sectors of boundary electric flux that
a reduced-basis method would have to enumerate, and their number is
$n^{L-1}$. In the literature on entanglement in gauge theories they are
the superselection sectors of the electric
center~\cite{Casini14a,Ghosh15a}.

For the $\lambda=0$ ground state the distribution of the $e_j$ is uniform
over the solutions of Eq.~\eqref{eq:neutral}. The argument is that of
Proposition~\ref{M-prop:stat} with the roles of $X_{r_j}$ and $B_j$
exchanged: by Eq.~\eqref{M-eq:weyl} the conjugation
$B_j^{\dagger}(\,\cdot\,)B_j$ multiplies $\prod_i X_{r_i}^{k_i}$ by
$\omega^{k_{j+1}-k_j}$, so that only constant $k$ contributes. The Shannon
entropy of the electric flux through the seam is then
\begin{equation}
  S = (L-1)\ln n .
  \label{eq:entropy}
\end{equation}
For $n=2$ this is the entanglement entropy of the toric-code ground state
across a cut
of length $L$~\cite{Hamma05a}. The merge creates the superposition over all
sectors coherently, with $L-1$ measurements, without enumerating them. The
$n^{L-1}$ outcomes of the plaquette measurement and the $n^{L-1}$ sectors
of electric flux are related by a Fourier transform.

\subsection{Merge by weak measurement}
\label{sec:weak}

The projective measurement of the seam plaquettes can be replaced by a
weak one. This subsection shows that the weak measurement, followed by the
correction of Proposition~\ref{M-prop:correct}, prepares at constant depth
a reference state of the form
\begin{equation}
  \ket{\Psi_\theta}
  := \ket{\psi_A}\otimes\pket{\theta}^{\otimes(L-1)}\otimes\ket{\psi_B} ,
  \label{eq:tiltedRef}
\end{equation}
in which every seam plaquette is in the normalized state
\begin{equation}
  \pket{\theta}_p \propto \cos\theta\,\pket{\tilde 0}_p + \sin\theta\,\pket{0}_p
  \label{eq:tilt}
\end{equation}
of its dual variable. The state~\eqref{eq:tiltedRef} interpolates between
the two merged states: it is the magnetically merged
state~\eqref{eq:magRefDual} for $\theta=0$ and the electrically merged
state~\eqref{eq:eleRefDual} for $\theta=\pi/2$. We call it the
\emph{tilted reference state} and its seam the \emph{tilted seam}. It is a
low-cost option that improves the merged reference state without a
variational circuit; its fidelity is examined numerically in
Sec.~\ref{sec:tilted}.

Let every seam plaquette $p_j$ be coupled to an ancillary $n$-level system
with basis $\ket{\alpha}$, $\alpha\in\Zn$, prepared in the state
\begin{equation}
  \ket{\varphi} = \sum_{\alpha\in\Zn}g_\alpha\ket{\alpha},
  \label{eq:ancilla}
\end{equation}
where $\sum_\alpha|g_\alpha|^{2}=1$. The coupling is the controlled-shift
operation $\sum_{\beta}P_j(\beta)\otimes X^{\beta}$, which shifts the
ancilla by the magnetic flux of $p_j$, where $X$ is the shift operator of
the ancilla. The ancilla is then measured in the basis $\ket{\alpha}$. An
outcome $\alpha$ applies to the gauge field the operator
\begin{equation}
  M_j(\alpha) := \sum_{\beta\in\Zn}g_{\alpha-\beta}\,P_j(\beta) ,
  \label{eq:kraus}
\end{equation}
and $\sum_{\alpha}M_j(\alpha)^{\dagger}M_j(\alpha)=\id$. For
$g_\alpha=\delta_{\alpha,0}$ the ancilla starts in $\ket{0}$ and the
measurement is the projective measurement of $B_j$.

\begin{proposition}[Merge by weak measurement]
\label{prop:weak}
Let the seam plaquettes be measured weakly on
$\ket{\Psi_{\mathrm{ele}}}$, with outcomes
$\alpha=(\alpha_1,\dots,\alpha_{L-1})$. For arbitrary block states the
outcomes are independent and uniform. The correction
$U_\alpha=\prod_{j=1}^{L}X_{r_j}^{\,c_j}$ with
$c_j=-\sum_{i=j}^{L-1}\alpha_i \pmod n$ and $c_L=0$ maps the
post-measurement state to the outcome-independent state
\begin{equation}
  \ket{\Phi(g)} := n^{(L-1)/2}\prod_{j=1}^{L-1}
  \Bigl[\sum_{\beta\in\Zn}g_{-\beta}\,P_j(\beta)\Bigr]\ket{\Psi_{\mathrm{ele}}},
  \label{eq:weakmerged}
\end{equation}
which satisfies the Gauss law at every vertex.
\end{proposition}

\begin{proof}
By Proposition~\ref{M-prop:stat} the states $\ket{\Psi_\beta}$ of
Eq.~\eqref{M-eq:Psibeta} are orthonormal and
$\ket{\Psi_{\mathrm{ele}}}=n^{-(L-1)/2}\sum_{\beta}\ket{\Psi_\beta}$.
Hence
$\prod_jM_j(\alpha_j)\ket{\Psi_{\mathrm{ele}}}=n^{-(L-1)/2}\sum_{\beta}\prod_jg_{\alpha_j-\beta_j}\ket{\Psi_\beta}$,
with the squared norm $n^{-(L-1)}$ for every $\alpha$, which is the
probability of the outcome. As in the proof of
Proposition~\ref{M-prop:correct},
$U_\alpha P_j(\beta)U_\alpha^{\dagger}=P_j(\beta+c_j-c_{j+1})=P_j(\beta-\alpha_j)$,
so that
$U_\alpha M_j(\alpha_j)U_\alpha^{\dagger}=\sum_{\beta}g_{-\beta}P_j(\beta)$
for every outcome, and
$U_\alpha\ket{\Psi_{\mathrm{ele}}}=\ket{\Psi_{\mathrm{ele}}}$. The
operators $P_j(\beta)$ and $U_\alpha$ commute with all $G_v$.
\end{proof}

The classical processing and the correction are those of
Proposition~\ref{M-prop:correct}, with the outcomes $\alpha_j$ in place of
$\beta_j$, and the quantum depth is constant.

In terms of the states of definite magnetic flux on the seam,
\begin{equation}
  \ket{\Phi(g)} = \sum_{\beta\in\Zn^{L-1}}\;\prod_{j=1}^{L-1}g_{-\beta_j}\,\ket{\Psi_\beta} ,
  \label{eq:weaksum}
\end{equation}
so that $|g_{-\beta}|^{2}$ is the weight of the magnetic flux $\beta$ on a
seam plaquette. In the dual basis the state $\ket{\Psi_\beta}$ has the
seam plaquette $p_j$ in the state $\pket{\tilde\beta_j}_{p_j}$, because
$P_j(\beta_j)$ projects onto this state and its overlap with $\pket{0}_{p_j}$
is $n^{-1/2}$. Equation~\eqref{eq:weaksum} therefore becomes
\begin{equation}
  \ket{\Phi(g)} = \ket{\psi_A}\otimes
  \bigotimes_{j=1}^{L-1}\Bigl[\sum_{\beta\in\Zn}g_{-\beta}\pket{\tilde\beta}_{p_j}\Bigr]
  \otimes\ket{\psi_B} .
  \label{eq:weaksum2}
\end{equation}
The choice $g_\beta=\delta_{\beta,0}$ gives $\ket{\Psi_{\mathrm{mag}}}$,
and the uniform choice $g_\beta=n^{-1/2}$, for which the ancilla carries no
information, gives $\ket{\Psi_{\mathrm{ele}}}$. For $g_0=a$ and
$g_\beta=b$ for $\beta\neq0$, with real $a$ and $b$, every seam plaquette
is in the state $(a-b)\pket{\tilde 0}_p+b\sqrt{n}\,\pket{0}_p$, since
$\sum_{\beta}\pket{\tilde\beta}_p=\sqrt{n}\,\pket{0}_p$ by
Eq.~\eqref{M-eq:fluxvsdual}. The state $\ket{\Phi(g)}$ is then the tilted
reference state~\eqref{eq:tiltedRef} with $\tan\theta=b\sqrt{n}/(a-b)$.

\subsection{Optimality of zero magnetic flux on the seam}
\label{sec:zeroflux}

The correction of Proposition~\ref{M-prop:correct} brings every outcome
of the plaquette measurement to zero magnetic flux on the seam. It could
equally bring it to any other pattern $\beta$ of magnetic flux. The
following proposition shows that zero flux is the best choice at every
coupling.

\begin{proposition}[Optimality of zero flux]
\label{prop:zeroflux}
Let $\ket{\Omega_A}$, $\ket{\Omega_B}$ and $\ket{\Omega_{AB}}$ be the
ground states of the two blocks and of the merged lattice at the same
coupling $0\le\lambda<\infty$, let the blocks be in their ground states,
$\ket{\psi_A}=\ket{\Omega_A}$ and $\ket{\psi_B}=\ket{\Omega_B}$, and let
$\ket{\Psi_\beta}$ be the state of
Eq.~\eqref{M-eq:Psibeta} with the magnetic fluxes
$\beta=(\beta_1,\dots,\beta_{L-1})$ on the seam plaquettes. Then
\begin{equation}
  \bigl|\langle\Omega_{AB}|\Psi_\beta\rangle\bigr|
  < \langle\Omega_{AB}|\Psi_{0}\rangle
  \label{eq:zeroflux}
\end{equation}
for every $\beta\neq0$, where $\ket{\Psi_0}=\ket{\Psi_{\mathrm{mag}}}$
and the phases of the ground states are chosen as in the proof.
\end{proposition}

\begin{proof}
In the dual basis $P_j(\beta_j)$ projects the seam plaquette $p_j$ onto
$\pket{\tilde\beta_j}_{p_j}$, and the overlap of $\pket{0}_{p}$ with
$\pket{\tilde\beta}_{p}$ is $n^{-1/2}$ for every $\beta$. Hence
\begin{equation}
  \ket{\Psi_\beta} = \ket{\Omega_A}\otimes
  \bigotimes_{j=1}^{L-1}\pket{\tilde\beta_j}_{p_j}\otimes\ket{\Omega_B} .
  \label{eq:Psibetadual}
\end{equation}
The Hamiltonian~\eqref{eq:dualham} has nonpositive off-diagonal elements
in the dual basis, which arise from the shifts $S_p$ and connect all basis
states. By the Perron--Frobenius
theorem~\cite{Horn13a} its ground state is unique and
has strictly positive amplitudes, up to a global phase. This holds both for
the blocks and for the merged lattice. Let $a(m_A)$, $b(m_B)$ and
$c(m_A,m,m_B)$ be the positive amplitudes of $\ket{\Omega_A}$,
$\ket{\Omega_B}$ and $\ket{\Omega_{AB}}$, where $m_A$ and $m_B$ denote
the dual variables of the blocks and $m=(m_1,\dots,m_{L-1})$ those of the
seam. By Eqs.~\eqref{eq:Psibetadual} and~\eqref{M-eq:fluxvsdual},
\begin{equation}
  \langle\Omega_{AB}|\Psi_\beta\rangle = n^{-(L-1)/2}
  \sum_{m_A,m,m_B} c(m_A,m,m_B)\,a(m_A)\,b(m_B)\,
  \omega^{-\beta\cdot m} .
  \label{eq:overlapbeta}
\end{equation}
All terms are positive for $\beta=0$. For $\beta\neq0$ the phases
$\omega^{-\beta\cdot m}$ are not all equal, and the triangle inequality
gives Eq.~\eqref{eq:zeroflux}.
\end{proof}

The fidelity $|\langle\Omega_{AB}|\Psi_\beta\rangle|^2$ with the ground
state (Sec.~\ref{sec:fidelity}) is therefore largest for $\beta=0$: among
the states of definite magnetic flux on the seam, the magnetically merged
state is the closest to the ground state at every coupling. The statement concerns states of definite flux only. A
superposition of flux patterns, such as the electrically merged state or
the tilted reference state of Sec.~\ref{sec:weak}, can have a higher
fidelity.

\section{The special case \texorpdfstring{$\Zt$}{Z2}}
\label{sec:Z2}

This section specializes the scheme to the gauge group $\Zt$, for which
every link is a qubit and all operations of the merging step are Pauli
measurements and Pauli gates.

For $n=2$ one has $\omega=-1$, the operators $X_l$ and $Z_l$ are the Pauli
matrices, and $X_l^{\dagger}=X_l$, $Z_l^{\dagger}=Z_l$. The orientation of
the links is immaterial,
\begin{align}
  G_v &= \prod_{l\ni v}X_l, \label{eq:Z2gauss}\\
  B_p &= \prod_{l\in p}Z_l, \label{eq:Z2plaq}
\end{align}
and the Hamiltonian~\eqref{M-eq:ham} of the main text becomes
\begin{equation}
  H = -2\sum_{p}B_p - 2\lambda\sum_{l}X_l .
  \label{eq:Z2ham}
\end{equation}
The electric flux on a link takes two values: $X_l=+1$ corresponds to no
flux and $X_l=-1$ to one flux line. The Gauss law $G_v=\id$ states that an
even number of flux lines meets at every vertex, so that the lines form
closed loops. The state of zero electric flux on a link is $\ket{+}$. At
$\lambda=0$ the ground state is the stabilizer state of the surface
code~\cite{Kitaev03a},
the equal-weight superposition of all loop configurations,
Eq.~\eqref{M-eq:loopgas}. The deconfined and the confined phase are
separated by the transition at
$\lambda_c\approx0.33$~\cite{Blote02a,Linsel24a}.

\subsection{Dual basis and duality}

The dual variable of a plaquette takes the values $m_p\in\{0,1\}$ and
defines an Ising spin on the plaquette, with $\sigma^z_p=(-1)^{m_p}$ and
with $\sigma^x_p$ flipping $m_p$. By Eq.~\eqref{M-eq:dualshift} the
plaquette operator $B_p$ is represented by $\sigma^x_p$. The electric
flux on a link is the difference of the dual variables of the two
plaquettes $p$ and $q$ that share it, so that $X_l$ is represented by
$\sigma^z_p\sigma^z_q$, and by $\sigma^z_{p(l)}$ for a boundary link $l$,
which belongs to one plaquette $p(l)$ only. In the physical sector the
Hamiltonian~\eqref{eq:Z2ham} is therefore represented by
\begin{equation}
  H_{\mathrm{clock}} = -2\sum_{p}\sigma^x_p - 2\lambda\sum_{\langle pq\rangle}\sigma^z_p\sigma^z_q
      - 2\lambda\sum_{l\in\partial}\sigma^z_{p(l)} ,
  \label{eq:Z2ising}
\end{equation}
where $\langle pq\rangle$ runs over the pairs of plaquettes that share a
link and $\partial$ is the set of boundary links. This is the case $n=2$
of the clock Hamiltonian~\eqref{eq:dualham}. It is the transverse-field Ising
model on the plaquettes with a longitudinal field on the boundary, the
open-boundary form of the Wegner duality~\cite{Wegner71a,Kogut79a}. The
magnetic term is the transverse field and the electric term the Ising
coupling.

\subsection{Lattice surgery}

The electrically merged state has the rungs in the state $\ket{+}$,
\begin{equation}
  \ket{\Psi_{\mathrm{ele}}} = \ket{\psi_A}\otimes
  \bigotimes_{j=1}^{L}\ket{+}_{r_j}\otimes\ket{\psi_B} .
  \label{eq:Z2ele}
\end{equation}
The seam plaquette operator $B_j=Z_{r_j}Z_{b_j}Z_{r_{j+1}}Z_{a_j}$ is a
product of four Pauli operators. Its measurement returns
$\pm1=(-1)^{\beta_j}$ with equal probabilities
(Proposition~\ref{M-prop:stat}), and the correction~\eqref{M-eq:cj} reads
\begin{equation}
  c_j = \sum_{i=j}^{L-1}\beta_i \pmod 2 .
  \label{eq:Z2cj}
\end{equation}
A Pauli $X$ is applied to the rung $r_j$ if the number of outcomes $-1$ on
the seam plaquettes above it is odd. Equivalently, every seam plaquette
with outcome $-1$ (a magnetic vortex) is connected to the upper end of the
seam by a string of $X$ operators.
The result is the magnetically merged state $\ket{\Psi_{\mathrm{mag}}}$,
with $B_j=+1$ on every seam plaquette. In the spin language of
Eq.~\eqref{eq:Z2ising} the two merged states differ in the seam spins
only, which are polarized along $\sigma^z=+1$ in
$\ket{\Psi_{\mathrm{ele}}}$ and along $\sigma^x=+1$ in
$\ket{\Psi_{\mathrm{mag}}}$.

In the language of the surface code this is the merge in which the
mediating stabilizers are of $Z$ type~\cite{Horsman12a}. The complementary
merge, which joins dangling links by measuring the vertex operators at the
seam, is unsuitable here: an outcome $-1$ of such a measurement is a
static charge, so that the intermediate state leaves the physical sector.
A further difference from the merge of surface codes is that for $\lambda\neq0$ the
plaquette operators inside the blocks are not stabilizers of the block
states; only the vertex operators are.

\subsection{Reference state and variational circuit}

The reference state is chosen according to Eq.~\eqref{M-eq:ref}:
$\ket{\Psi_{\mathrm{ele}}}$ for $\lambda\gg \lambda_c$ and
$\ket{\Psi_{\mathrm{mag}}}$ for $\lambda\ll \lambda_c$. The gates of the
sublayers~\eqref{M-eq:sublayerE} and~\eqref{M-eq:sublayerB} are Pauli
rotations, $\exp(-2i\phi X_l)$ on single links and $\exp(-2i\theta B_p)$
on the four links of a plaquette. By Eq.~\eqref{M-eq:layer} the plaquette
rotations act first on $\ket{\Psi_{\mathrm{ele}}}$ and the link rotations
first on $\ket{\Psi_{\mathrm{mag}}}$.

The fidelity of the merged reference state with the ground state is
analyzed for $\Zt$ and $\mathbb{Z}_3$ in Sec.~\ref{sec:fidelity}, and the
variational states obtained from the merged and from the fixed-point
reference state are compared numerically in Sec.~\ref{sec:vqenum}.

\section{Generalization to \texorpdfstring{$d+1$}{d+1} dimensions}
\label{sec:higher}

On a hypercubic lattice in $d$ space dimensions the links are
$(v,v+\hmu)$ with $\mu=1,\dots,d$, where $\hmu$ is the unit vector in the
direction $\mu$. This section considers $d\ge3$ and compares it with the
case $d=2$ of the main text. The case $d=1$ is simple: the seam is a
single rung without a plaquette, and the merge consists of
Proposition~\ref{M-prop:insert} alone. Entanglement across the rung cannot
be created by the gauge field alone; it has to be created by the hopping
terms of the matter, of the form $c^{\dagger}_{v}Z_{r}c_{w}$
(Sec.~\ref{sec:matter}). The electric flux on the rung equals the total
charge of block $A$, which is minus that of block $B$.

As in the main text, the link operators carry either the index $l$ of the
link or the ordered pair of its vertices, with
$X_{v,u}=X_{u,v}^{\dagger}$ and $Z_{v,u}=Z_{u,v}^{\dagger}$.
The Wilson loop operator, or simply Wilson loop, along a closed loop
$\loopC$ is the product of the link variables around the loop,
\begin{equation}
  W_\loopC := \prod_{(u,v)\in\loopC}Z_{u,v} ,
  \label{eq:wilson}
\end{equation}
where the product runs over the links of $\loopC$ in the sense of the
loop. The vertex operator is
\begin{equation}
  G_v = \prod_{\mu=1}^{d}X_{v,v+\hmu}\,X_{v,v-\hmu} .
  \label{eq:gaussd}
\end{equation}
There is one plaquette for every vertex $v$ and every pair $\mu<\nu$,
namely the plaquette in the $(\mu,\nu)$ plane with lower corner $v$. The
plaquette operator is labeled by $v$ and the plane,
\begin{equation}
  B_{v,\mu\nu} = Z_{v,v+\hmu}\,Z_{v+\hmu,v+\hmu+\hnu}\,
  Z_{v+\hmu+\hnu,v+\hnu}\,Z_{v+\hnu,v}.
  \label{eq:plaqd}
\end{equation}
It is the Wilson loop~\eqref{eq:wilson} around the plaquette.
By the Weyl relation~\eqref{M-eq:weyl}, the shift $X_l$ raises by one
unit the magnetic flux through every plaquette that traverses the link $l$
along its reference orientation, and lowers by one unit that through every
plaquette that traverses it against this orientation. This property is
used repeatedly in the lattice surgery below.

The Hamiltonian is Eq.~\eqref{M-eq:ham} with the sum over all plaquettes.
The gauge invariance~\eqref{M-eq:commute} holds without change, since a
vertex and a plaquette again share either two links or none; in the
former case the plaquette enters the vertex along one link and leaves it
along the other, and the two phases from Eq.~\eqref{M-eq:weyl} cancel. The phase
diagram of the ground state depends on $d$ and $n$. Monte Carlo
simulations of the four-dimensional Euclidean $\Zn$ theories ($d=3$) show a single
first-order transition for $n\le4$ and two transitions, with an
intermediate phase, for $n\ge5$~\cite{Creutz79a}.

\subsection{Lattice surgery}

Let the two blocks be joined along a hyperplane orthogonal to the
direction $1$.
The boundary vertices of the two blocks are $v_x$ and $w_x=v_x+\hat{1}$,
where $x$ runs over the vertices of a $(d-1)$-dimensional lattice
$\Lambda$, the \emph{seam lattice}, with directions $\mu=2,\dots,d$. The
rungs $r_x=(v_x,w_x)$ occupy the vertices of $\Lambda$, and the seam
plaquettes occupy its edges $k=(x,x+\hmu)$. The elementary squares
$(x,\mu\nu)$ of $\Lambda$ correspond to the cubes of the merged lattice
that contain four seam plaquettes. With the boundary links
$a_k=(v_x,v_{x+\hmu})$ and $b_k=(w_x,w_{x+\hmu})$, Eq.~\eqref{eq:plaqd}
gives the seam plaquette operator on the edge $k=(x,x+\hmu)$,
\begin{equation}
  B_k \equiv B_{x,x+\hmu} := B_{v_x,1\mu} =
  Z_{r_x}\,Z_{b_k}\,Z^{\dagger}_{r_{x+\hmu}}\,Z^{\dagger}_{a_k}.
  \label{eq:seamplaqd}
\end{equation}
Like the link operators, it is denoted either by the index $k$ of the edge
or by the ordered pair of its vertices, with
$B_{x+\hmu,x}=B_{x,x+\hmu}^{\dagger}$ for the reversed pair. The outcome
of its measurement is denoted likewise by $\beta_k\equiv\beta_{x,x+\hmu}$,
with $\beta_{x+\hmu,x}=-\beta_{x,x+\hmu}$.

Proposition~\ref{M-prop:insert} holds unchanged: with all rungs in the
state $\ket{\tz}$ the product state $\ket{\Psi_{\mathrm{ele}}}$ is
physical. The shift $X_{r_x}$ raises the magnetic flux on the seam edges
leaving $x$ and lowers it on the edges entering $x$. The number of
sectors of electric flux through the rungs is $n^{|\Lambda|-1}$, where $|\Lambda|\sim L^{d-1}$ is the number
of vertices of the seam lattice, so that the entropy created by the merge
follows the area law in every dimension.

For $d=2$ the seam lattice is a chain with $L$ vertices and $L-1$ edges,
and every outcome of the plaquette measurements can be removed
(Proposition~\ref{M-prop:correct}). For $d\ge3$ the seam lattice has more
edges than vertices, approximately $(d-1)|\Lambda|$ against $|\Lambda|$. A
correction by rung shifts can therefore exist only if the outcomes are
constrained.

\begin{proposition}[Bianchi identity on the seam]
\label{prop:bianchi}
For every elementary square $(x,\mu\nu)$ of the seam lattice,
\begin{equation}
  B_{x,x+\hmu}\,B_{x+\hmu,x+\hmu+\hnu}\,B_{x+\hmu+\hnu,x+\hnu}\,B_{x+\hnu,x}
  = B^{B}_{x,\mu\nu}\,\bigl(B^{A}_{x,\mu\nu}\bigr)^{\dagger},
  \label{eq:bianchi}
\end{equation}
where $B^{A}_{x,\mu\nu}=B_{v_x,\mu\nu}$ and $B^{B}_{x,\mu\nu}=B_{w_x,\mu\nu}$
are the plaquette operators of the two blocks in their boundary layers.
\end{proposition}

\begin{proof}
\sloppy Insert Eq.~\eqref{eq:seamplaqd}. The rung factors are
$Z_{r_x}Z^{\dagger}_{r_{x+\hmu}}$, $Z_{r_{x+\hmu}}Z^{\dagger}_{r_{x+\hmu+\hnu}}$,
$Z_{r_{x+\hmu+\hnu}}Z^{\dagger}_{r_{x+\hnu}}$ and $Z_{r_{x+\hnu}}Z^{\dagger}_{r_x}$,
and they cancel. The factors on the links of block $B$ combine to
$Z_{w_x,w_{x+\hmu}}Z_{w_{x+\hmu},w_{x+\hmu+\hnu}}Z_{w_{x+\hmu+\hnu},w_{x+\hnu}}Z_{w_{x+\hnu},w_x}$,
which is $B_{w_x,\mu\nu}$ by Eq.~\eqref{eq:plaqd}, and those on the links
of block $A$ to the adjoint of $B_{v_x,\mu\nu}$.
\end{proof}

Equation~\eqref{eq:bianchi} states that the total magnetic flux out of an
elementary cube vanishes. For the outcomes it gives
\begin{equation}
  \beta_{x,x+\hmu}+\beta_{x+\hmu,x+\hmu+\hnu}
  +\beta_{x+\hmu+\hnu,x+\hnu}+\beta_{x+\hnu,x}
  = \beta^{B}_{x,\mu\nu}-\beta^{A}_{x,\mu\nu} \pmod n,
  \label{eq:curl}
\end{equation}
where the right-hand side is the difference of the magnetic fluxes of the
blocks in their boundary layers. If both blocks have $B=\id$ there, as at
$\lambda=0$, the outcomes have zero circulation around every square of the
seam lattice.

\begin{proposition}[Measurement and correction]
\label{prop:higher}
Let the seam lattice be a rectangular box, and let the block states satisfy
$B^{A}_{x,\mu\nu}=B^{B}_{x,\mu\nu}=\id$ on all boundary-layer plaquettes
parallel to the seam. Then:
\begin{enumerate}
\item Every outcome has the form
  \begin{equation}
    \beta_{x,x+\hmu} = c_{x+\hmu}-c_x \pmod n
    \label{eq:potential}
  \end{equation}
  for a function $c:\Lambda\to\Zn$ that is unique up to a constant, and the
  $n^{|\Lambda|-1}$ such outcomes are equally probable.
\item The correction
  \begin{equation}
    U_\beta = \prod_{x\in\Lambda}X_{r_x}^{\,c_x}
  \end{equation}
  maps the post-measurement state to the outcome-independent state
  \begin{equation}
    \ket{\Psi_{\mathrm{mag}}} = n^{(|\Lambda|-1)/2}\prod_{k}P_{k}(0)\ket{\Psi_{\mathrm{ele}}},
    \label{eq:mergedd}
  \end{equation}
  where $P_k(\beta)$ is the projector onto the eigenvalue $\omega^{\beta}$
  of $B_k$ and the product runs over the edges of $\Lambda$. This state is
  physical and has $B_k=\id$ on every seam plaquette.
\end{enumerate}
\end{proposition}

\begin{proof}
Let $\chi(s)=\bra{\Psi_{\mathrm{ele}}}\prod_{k}B_{k}^{s_{k}}\ket{\Psi_{\mathrm{ele}}}$,
with one $s_k\in\Zn$ per edge of $\Lambda$. Conjugation by $X_{r_x}$
multiplies the product by $\omega^{(\operatorname{div} s)_x}$, where
$(\operatorname{div} s)_x$ is the sum of $s$ over the edges leaving $x$ minus the
sum over the edges entering $x$. As in Proposition~\ref{M-prop:stat},
$\chi(s)=0$ unless $\operatorname{div} s=0$. On a box every such $s$ is a combination
of boundaries of elementary squares, and by
Proposition~\ref{prop:bianchi} and the assumption the corresponding product
of seam plaquette operators acts as the identity. Hence $\chi(s)=1$ if
$\operatorname{div} s=0$ and $\chi(s)=0$ otherwise. The Fourier transform of this
function is the uniform distribution on the configurations orthogonal to
all $s$ with $\operatorname{div} s=0$, which are exactly the
configurations~\eqref{eq:potential}. Part~2 follows as in
Proposition~\ref{M-prop:correct}: for $k=(x,x+\hmu)$,
$U_\beta B_{k}U_\beta^{\dagger}=\omega^{c_{x+\hmu}-c_x}B_{k}$, so
that each projector $P_{k}(\beta_{k})$ is mapped to $P_{k}(0)$, and
$U_\beta\ket{\Psi_{\mathrm{ele}}}=\ket{\Psi_{\mathrm{ele}}}$.
\end{proof}

The function $c$ is obtained by fixing $c=0$ on a reference rung and
summing $\beta$ along any path of the seam lattice to $x$. The result does
not depend on the path because the circulation of $\beta$ vanishes.
Equation~\eqref{M-eq:cj} is the special case of a chain with the reference
at $j=L$. The correction is again a single layer of one-qudit gates.

Proposition~\ref{prop:higher} assumes a seam lattice with open boundaries.
Periodic boundaries are discussed subsequently in Sec.~\ref{sec:periodic}.

\subsection{Periodic boundaries}
\label{sec:periodic}

The main text and Proposition~\ref{prop:higher} assume open boundaries.
Periodic boundaries affect the scheme at three levels: the dual basis, the
seam insertion and the correction.

The first level is the dual basis. For a periodic direction $\mu$, let
$w_\mu\in\Zn$ be the electric flux through a hypersurface (a line for
$d=2$) that cuts the lattice across the direction $\mu$, that is, the sum
of $e_l$ over the links in direction $\mu$ that cross it. By the Gauss law
it does not depend on the position of the hypersurface. We call it the
\emph{winding} of the electric flux around the direction $\mu$. The
plaquette operators and the Hamiltonian conserve it, and the Wilson loop
around the direction $\mu$ changes it by one unit. The dual basis of
Lemma~\ref{M-lem:dual} is specific to $d=2$, where the windings enter as
follows. On a cylinder the divergence-free configurations are labeled by
the dual variables and by the winding $w$, so that the physical sector has
dimension $n^{N_p+1}$, and Eq.~\eqref{M-eq:dualproduct} holds in every
sector of fixed $w$. On a torus the sectors are labeled by the two
windings; in addition, a common shift of all dual variables leaves the
electric flux unchanged, so that a sector has dimension $n^{N_p-1}$.
Correspondingly, $\prod_pB_p=\id$ on a torus, and the total magnetic flux
vanishes. For $\lambda>0$ a winding flux line costs electric energy, and
the ground state lies in the sector of zero winding. At $\lambda=0$ the
sectors are degenerate, and Lemma~\ref{M-lem:unique} holds for each value
of the windings.

The second level is the seam insertion. Proposition~\ref{M-prop:insert}
does not depend on the boundary conditions: with all rungs in the state
$\ket{\tz}$ the product state $\ket{\Psi_{\mathrm{ele}}}$ is physical. Its
winding around a direction $\mu\ge2$ along the seam is the sum of the
windings of the blocks, since a hypersurface across $\mu$ cuts no rung. If
the lattice is periodic in the direction $1$ (the merging direction), the blocks are joined at two
seams, with seam lattices $\Lambda$ and $\Lambda'$, and the rungs of both
are inserted in the state $\ket{\tz}$. The winding around the direction
$1$ is the electric flux through the rungs of either seam and vanishes. The
seam plaquette operators conserve the windings. With the blocks in their
ground states at $\lambda>0$, both merged states therefore lie in the
sector of zero winding of the merged lattice.

The third level is the correction, which is affected by periodicity along
the seam. Suppose that the seam lattice is periodic in a direction $\mu$;
periodicity of the merged lattice in the direction $1$ is discussed below.
Let $\loopC$ be a closed loop of the seam lattice that winds around the
direction $\mu$. In
the merged lattice it corresponds to a closed ribbon of seam plaquettes,
one for every edge of $\loopC$. The Bianchi identity~\eqref{eq:bianchi}
constrains the outcomes only around the elementary squares of the seam
lattice, and $\loopC$ is not the boundary of a set of such squares. The
rung factors still cancel around $\loopC$, and
\begin{equation}
  \prod_{(x,y)\in\loopC}B_{x,y} = W^{B}_{\loopC}\,\bigl(W^{A}_{\loopC}\bigr)^{\dagger},
  \label{eq:holonomy}
\end{equation}
where the product runs over the edges of $\loopC$ in the sense of the
loop, and $W^{A}_{\loopC}$ and $W^{B}_{\loopC}$ are the Wilson
loops~\eqref{eq:wilson} of the two blocks along the images of $\loopC$ in
their boundary layers, on the links $a_k$ and $b_k$, respectively. We call
the right-hand side of Eq.~\eqref{eq:holonomy} the \emph{relative Wilson
loop} of the blocks. Let
\begin{equation}
  (\operatorname{curl} \beta)_\loopC := \sum_{(x,y)\in\loopC}\beta_{x,y} \pmod n
  \label{eq:circulation}
\end{equation}
denote the circulation of $\beta$ around $\loopC$ in the seam lattice,
which in the merged lattice is the total magnetic flux through the
ribbon. By Eq.~\eqref{eq:holonomy} it is the measured value of the
relative Wilson loop; in the
surface code this is the logical joint measurement performed by lattice
surgery~\cite{Horsman12a}. The rung shifts cannot remove it. It is removed
instead by shifts inside one block. Let
\begin{equation}
  R_\mu = \prod_{l}X_l
  \label{eq:membrane}
\end{equation}
be the product of the shifts on the links of block $B$ in direction $\mu$
that cross a hypersurface across $\mu$, which extends from the seam to the
opposite boundary of the block. Its eigenvalue is $\omega^{-w^{B}_{\mu}}$,
where $w^{B}_{\mu}$ is the winding of block $B$. By
Eq.~\eqref{M-eq:weyl}, $R_\mu$ raises the circulation of $\beta$ around
every loop that winds once around the direction $\mu$ by one unit and
leaves the circulation around every square unchanged. After
$R_\mu$ is applied $-(\operatorname{curl} \beta)_\loopC$ times, the outcomes are of
the form~\eqref{eq:potential}, and
the rung shifts remove them as in Proposition~\ref{prop:higher}. If block
$B$ has a definite winding, as in its ground state, $R_\mu$ multiplies
$\ket{\Psi_{\mathrm{ele}}}$ by a phase, and the corrected state is again
the outcome-independent state~\eqref{eq:mergedd}. The correction remains
a single layer of one-qudit gates. At $\lambda=0$, where the sectors are
degenerate, the blocks can alternatively be prepared in eigenstates of the
Wilson loops with equal eigenvalues; the circulation then vanishes for
every outcome.

These statements include $d=2$. On a cylinder that is periodic along the
seam, the seam lattice is a ring with $L$ vertices and $L$ edges, the sum
of the outcomes is the measured value of the relative Wilson loop around
the cylinder, and $R_2$ is
a string of shifts on the vertical links of one row of block $B$.

Periodicity in the direction $1$ alone does not change the correction,
except that the two seam lattices are corrected separately, each as in
Proposition~\ref{prop:higher}. If the merged lattice is
periodic both along and across the seam, the hypersurface of $R_\mu$ ends
on the second seam lattice $\Lambda'$ and not on an open boundary, and
$R_\mu$ transfers the circulation from $\Lambda$ to $\Lambda'$. The
circulation that remains there is the value of a product of plaquette
operators of the two blocks, on surfaces that connect the loops on
$\Lambda$ and on $\Lambda'$. It vanishes at $\lambda=0$. For $\lambda>0$
it does not, and the magnetic merge is approximate.

\subsection{Reference state and variational circuit}

At $\lambda=0$ the assumption of Proposition~\ref{prop:higher} holds, and
the merged state is the $\lambda=0$ ground state of the merged lattice by
the argument of Proposition~\ref{M-prop:exact}, provided that the state
with all $G_v=\id$ and all plaquette operators equal to $\id$ is unique.
This is the case for a box with open boundaries.

Away from $\lambda=0$ the plaquette operators of the blocks in the
boundary layers are not equal to $\id$, and the right-hand side of
Eq.~\eqref{eq:curl} is nonzero in general. Two consequences follow.
First, the measurement of the seam plaquettes also measures the
differences $\beta^{B}-\beta^{A}$ and thereby disturbs the boundary
plaquettes of the blocks. Second, only the part of $\beta$ of the
form~\eqref{eq:potential} can be removed by rung shifts. The magnetic
merge is then approximate, with a residual determined by the density of
magnetic flux in the boundary plaquettes, which the variational circuit of
the main text has to remove. For $d=2$ this complication is absent, since
the seam lattice has no squares.

The assumption of Proposition~\ref{prop:higher} can be enforced at every
$\lambda$ by a modification of the block Hamiltonians. A product state
$\ket{\psi_A}\otimes\ket{\psi_B}$ is an eigenstate of the right-hand side
of Eq.~\eqref{eq:bianchi} only if $\ket{\psi_A}$ is an eigenstate of
$B^{A}_{x,\mu\nu}$ and $\ket{\psi_B}$ of $B^{B}_{x,\mu\nu}$. The magnetic
fluxes through the two boundary layers therefore have to be sharp and equal;
no choice of the block states correlates fluctuating fluxes. The
boundary-layer plaquettes parallel to the seam consist of the boundary
links $a_k$ and $b_k$ only. If the electric term is omitted on these links
in the block Hamiltonians, the operators $B^{A}_{x,\mu\nu}$ and
$B^{B}_{x,\mu\nu}$ commute with their block Hamiltonians, and the block
states can be prepared in the sector in which all of them equal $\id$,
which is expected to contain the block ground states. The magnetic merge
is then exact in the sense of Proposition~\ref{prop:higher} at every
$\lambda$. The reference state deviates from the target on the boundary
links as well as on the rungs, so that the seam is effectively three
layers thick. The deviation remains confined to the seam, and the
electric term on the boundary links has to be restored by the variational
circuit.

Alternatively, with unmodified blocks, the remaining magnetic fluxes can
be moved off the seam. The rung shifts are first chosen to minimize the
number of seam plaquettes with nonzero magnetic flux that is compatible
with the measured circulations. For $\Zt$ in $d=3$ space dimensions this
is a minimum-weight matching problem on the dual of the seam lattice, as in
the decoding of the surface code. Each remaining flux is then removed by a
shift on a boundary link of its seam plaquette. By Eq.~\eqref{M-eq:weyl}
the shift $X_{a_k}$ lowers the magnetic flux of the seam plaquette on the
edge $k$ by one unit and that of no other seam plaquette, and it changes
the fluxes of the plaquettes of block $A$ that contain $a_k$ such that
Eq.~\eqref{eq:curl} holds with a vanishing left-hand side; the shift
$X_{b_k}$ acts likewise on block $B$. Every seam plaquette then has
$B_k=\id$ for every outcome, and the correction is still a single layer of
one-qudit gates.

This correction differs from that of Sec.~\ref{sec:periodic} in one
respect. The shift $R_\mu$ multiplies a block state of definite winding by
a phase, whereas a boundary-link shift changes the block state. The
corrected state therefore depends on the outcome and is not the
projection~\eqref{eq:mergedd}: the measured flux differences are
transferred from the seam to the boundary layers of the blocks, and the
magnetic merge remains approximate. Moreover, the outcome determines only
the difference $\beta^{B}-\beta^{A}$ and not the block that carries the
flux. A shift on the block that carries it removes the flux line, whereas a
shift on the other block extends the flux line into that block.

As a minimal numerical test, the two variants were compared by exact
diagonalization for $\Zt$ on the smallest lattice with a square of the
seam lattice, a cube of
$2\times2\times2$ vertices merged from two single plaquettes. At
$\lambda=0.2$ the fidelity with the ground state, averaged over the
outcomes, is $0.76$ with rung shifts alone, $0.85$ with the additional
boundary-link shifts and $0.95$ with the modified block Hamiltonians; the
same order holds for $0.05\le\lambda\le0.5$.

The suitability of the electrically and of the magnetically merged
reference state depends on the phase diagram~\cite{Creutz79a}. In a gapped
phase the fidelity of the merged reference state with the ground state is
expected to obey an area law, $-\ln F\propto|\Lambda|$, and a shallow
variational circuit is expected to suffice. In a gapless phase the
fidelity may in addition decay as a power law of the block size
(orthogonality catastrophe), and the variational circuit encounters the
depth requirement of a critical point throughout the phase.

\section{Fermionic matter}
\label{sec:matter}

The main text and the preceding sections treat the pure gauge theory. This
section examines the scheme in the presence of fermions, for the $\Zn$
gauge theory in $2+1$ dimensions. The merge itself is unchanged, but the
magnetically merged state is no longer exact at $\lambda=0$.

\subsection{Model}

Let one fermionic mode $c_v$ reside on each vertex $v=(x,y)$, with number
operator $n_v=c_v^{\dagger}c_v$, and let $s_v=0$ on the even sublattice
($x+y$ even) and $s_v=1$ on the odd one. The charge of a \emph{staggered fermion}
is
\begin{equation}
  q_v := n_v - s_v ,
  \label{eq:charge}
\end{equation}
and the Gauss law becomes
\begin{equation}
  G_v\ket{\psi} = \omega^{-q_v}\ket{\psi}
  \label{eq:gaussmatter}
\end{equation}
for every vertex. Since $G_v$ takes the value
$\omega^{-(\operatorname{div} e)_v}$, this states that the electric flux
leaving a vertex equals its charge, $(\operatorname{div} e)_v=q_v$ modulo $n$.
Equivalently, the physical states are invariant under the gauge generators
\begin{equation}
  \mathcal{G}_v := \omega^{q_v}\,G_v ,
  \label{eq:generator}
\end{equation}
and an operator is gauge invariant if it commutes with every
$\mathcal{G}_v$.

The Hamiltonian is
\begin{equation}
  H_{\mathrm{full}} = H
  - t\sum_{l}\bigl(c_{v}^{\dagger}Z_l\,c_{v'} + \mathrm{h.c.}\bigr)
  + m\sum_{v}(-1)^{s_v}\,n_v ,
  \label{eq:hammatter}
\end{equation}
where $H$ is the gauge Hamiltonian~\eqref{M-eq:ham}, the remaining terms
are the hopping and the staggered mass of the fermions, and $l=(v,v')$ is
the link oriented from $v$ to $v'$. The hopping term moves a fermion from
$v'$ to $v$ and raises the electric flux on the link by one unit, so that
it commutes with every $\mathcal{G}_v$. At half filling and
$t=0$ the fermions occupy the odd sublattice, all charges vanish, and the
pure gauge theory is recovered.

On a block with open boundaries the product of all vertex operators is
the identity, so that Eq.~\eqref{eq:gaussmatter} requires
\begin{equation}
  \sum_{v} q_v \equiv 0 \pmod n .
  \label{eq:neutralmatter}
\end{equation}
Each block is neutral modulo $n$. With a conserved fermion number, each
block also has a fixed number of fermions.

Staggered fermions are considered here for convenience; the merge does not
depend on this choice. They are the standard discretization of a Dirac
field with one component per site~\cite{Kogut75a}: the two sublattices
represent particles and antiparticles, and the staggered mass term is the
Dirac mass. Three properties make them convenient here. First, the
half-filled state with the fermions on the odd sublattice has $q_v=0$ at
every vertex, so that the pure gauge theory is recovered exactly at $t=0$.
Second, a block with equally many even and odd vertices is neutral at half
filling, as required by Eq.~\eqref{eq:neutralmatter}. Third, the mass $m$
opens a gap at half filling, so that a single parameter interpolates
between gapped and gapless matter.

An alternative is a spinless fermion with charge $q_v=n_v$ and a chemical
potential, as for itinerant fermions coupled to a gauge field in
condensed-matter models. The
statements of this section hold for it with two modifications. The
neutrality condition~\eqref{eq:neutralmatter} then requires the fermion
number of each block to vanish modulo $n$. Moreover, no mass term opens a
gap, so that at generic filling the fermions have a Fermi surface, and
the difficulty found in Sec.~\ref{sec:mattertest} for $m=0$ is expected
to be the generic case. This alternative has not been examined
numerically.

\subsection{Dual basis and duality}
\label{sec:matterdual}

In the presence of charges the lines of electric flux end on the charges,
and the electric flux of a physical state is no longer divergence-free.
The dual basis of Lemma~\ref{M-lem:dual} is extended by a reference
configuration of electric flux for each configuration of the charges. Let
the number of fermions be fixed such that Eq.~\eqref{eq:neutralmatter}
holds, and let $\ket{\{n_v\}}$ denote the state of the fermions with the
occupations $n_v$, with the creation operators in a fixed order of the
vertices. Let $\mathcal{T}$ be a spanning tree of the lattice, that is, a
set of links that connects all vertices and contains no closed loop. For
a given configuration $\{n_v\}$ of the occupations, with the charges $q_v$
of Eq.~\eqref{eq:charge}, let $\varepsilon_l(\{n_v\})$ be the electric
flux that satisfies $(\operatorname{div}\varepsilon)_v=q_v$ at every
vertex and vanishes on the links outside $\mathcal{T}$. It is unique: the
removal of a link $l\in\mathcal{T}$ divides the tree into two parts, and
the Gauss law summed over the part $\mathcal{T}_l$ that contains the tail
of $l$ gives
\begin{equation}
  \varepsilon_l(\{n_v\}) = \sum_{v\in \mathcal{T}_l}q_v \pmod n .
  \label{eq:treeflux}
\end{equation}
The flux on a tree link is thus the total charge on one side of it.

\begin{lemma}[Dual basis with matter]
\label{lem:dualmatter}
Let $e_l(\{m_p\})$ denote the divergence-free electric flux of the dual
basis state $\pket{\{m_p\}}$ in Eq.~\eqref{M-eq:dualproduct}. For a
fixed number of fermions, the states
\begin{equation}
  \pket{\{n_v\};\{m_p\}} := \ket{\{n_v\}}\otimes
  \bigotimes_l\ket{\widetilde{f_l}}_l
  \label{eq:dualmatter}
\end{equation}
with the electric flux
\begin{math}
  f_l := \varepsilon_l(\{n_v\})+e_l(\{m_p\}) ,
\end{math}
one $n_v\in\{0,1\}$ per vertex and one $m_p\in\Zn$ per plaquette, form an
orthonormal basis of the physical sector.
\end{lemma}

\begin{proof}
For given occupations, an electric flux $e$ satisfies
$(\operatorname{div}e)_v=q_v$ if and only if $e-\varepsilon$ is
divergence-free. By Lemma~\ref{M-lem:dual} the divergence-free
configurations are in one-to-one correspondence with the dual variables.
\end{proof}

The physical sector is therefore the tensor product of the Fock space of
the fermions at fixed number and of one $n$-level system per plaquette.
The identification depends on the tree, and it is nonlocal in the charges
as well as in the links.

The gauge-invariant operators are represented as follows. The plaquette
operator $B_p$ adds one unit of electric flux circulating around $p$ and
does not change the occupations, so that it is represented by the shift
$S_p$ of Sec.~\ref{sec:dualbasis}, as without matter. The shift $X_l$ is
diagonal, with the electric flux $f_l$ on the link. In place of
Eq.~\eqref{eq:dualX},
\begin{equation}
  X_l \;\longrightarrow\; \omega^{-\varepsilon_l}\,T_p^{\dagger}T_q .
  \label{eq:dualXmatter}
\end{equation}
Here $\varepsilon_l=\varepsilon_l(\{n_v\})$ is the reference
flux~\eqref{eq:treeflux}, so that the factor $\omega^{-\varepsilon_l}$ is
diagonal in the occupations; it equals one for the links outside
$\mathcal{T}$. The hopping term on a link $l=(v,v')$ changes the charges at
$v$ and $v'$ and raises the electric flux on $l$ by one unit. If
$l\in\mathcal{T}$, the reference configuration of the new occupations
contains this unit, and the dual variables are unchanged. If
$l\notin\mathcal{T}$, the reference configuration changes by one unit of
flux along the tree from $v$ to $v'$, and the difference is one unit of
flux around the closed loop $\loopC_l$ that runs along $l$ from $v$ to
$v'$ and returns along the tree. Let $\eta_{l,p}$ be the winding number of
$\loopC_l$ around the plaquette $p$, counted positive in the
counterclockwise sense. Then
\begin{equation}
  c_v^{\dagger}Z_l\,c_{v'} \;\longrightarrow\;
  c_v^{\dagger}c_{v'}\prod_{p}S_p^{\,\eta_{l,p}} .
  \label{eq:dualhop}
\end{equation}
For $l\in\mathcal{T}$ the loop encloses no plaquette, and the product of
the shifts reduces to the identity. For $l\notin\mathcal{T}$ it represents
the Wilson loop~\eqref{eq:wilson} along $\loopC_l$, which is the product
of the plaquette operators enclosed by the loop.

In the physical sector the Hamiltonian~\eqref{eq:hammatter} is therefore
represented by
\begin{equation}
\begin{split}
  H_{\mathrm{full}} \;\longrightarrow\;{}
  & -\sum_{p}\bigl(S_p+S_p^{\dagger}\bigr)
    - \lambda\sum_{l}\bigl(\omega^{-\varepsilon_l}T_p^{\dagger}T_q
      + \mathrm{h.c.}\bigr) \\
  & - t\sum_{l}\Bigl(c_v^{\dagger}c_{v'}\prod_{p}S_p^{\,\eta_{l,p}}
      + \mathrm{h.c.}\Bigr)
    + m\sum_{v}(-1)^{s_v}\,n_v ,
\end{split}
  \label{eq:dualhammatter}
\end{equation}
where $T_q$ is replaced by the identity for a boundary link, as in
Eq.~\eqref{eq:dualham}. The gauge field has been eliminated on the tree:
the fermions hop without a phase on the $N_v-1$ links of $\mathcal{T}$,
and each of the remaining $N_p$ links closes one loop, around which the
hopping is dressed by the magnetic flux through the loop. The charges
enter the electric energy through $\varepsilon_l$. At $\lambda=0$ the
shifts $S_p$ are conserved, and in the sector with the magnetic fluxes
$\beta_p$ the fermions are free, with the phase
$\omega^{\sum_p\beta_p\,\eta_{l,p}}$ on the links outside the tree. For zero
magnetic flux this is the gauge $Z_l=1$, which is used in
Sec.~\ref{sec:mattermod}.

\subsection{Lattice surgery and variational circuit}

The merging step and the construction of the variational circuit remain
largely the same. A rung in the state of zero electric flux contributes
the factor one to the vertex operators at its two ends, so that the
product of two physical block states and the rungs obeys Eq.~\eqref{eq:gaussmatter} on
the merged lattice. The electrically merged state
$\ket{\Psi_{\mathrm{ele}}}$ is thus physical, as in
Proposition~\ref{M-prop:insert}.

The plaquette operators and the rung shifts commute with $G_v$ and do not
act on the fermions, so that they commute with every $\mathcal{G}_v$ and
preserve the Gauss law~\eqref{eq:gaussmatter}.
Propositions~\ref{M-prop:stat} and~\ref{M-prop:correct} hold without
change, since their proofs use only the Weyl relation~\eqref{eq:conjZ} and
the property $X_{r_j}\ket{\Psi_{\mathrm{ele}}}=\ket{\Psi_{\mathrm{ele}}}$
of the rungs, neither of which involves the fermions. The outcomes of the
plaquette measurements are thus independent and uniform for arbitrary
physical block states, the correction removes any outcome as before, and
the magnetically merged state is the normalized
projection~\eqref{M-eq:merged} of $\ket{\Psi_{\mathrm{ele}}}$ onto
$B_j=\id$ on the seam plaquettes.

The merged states retain their form in the dual basis of
Sec.~\ref{sec:matterdual}, if the tree of the merged lattice consists of
the trees of the two blocks and the rung $r_1$. By
Eq.~\eqref{eq:treeflux} the reference flux on $r_1$ is the total charge
of block $A$, which vanishes by Eq.~\eqref{eq:neutralmatter}, and the
other rungs are outside the tree. The reference configuration of the
merged lattice is then that of the blocks, with no flux on the rungs. Zero
electric flux on the rungs sets the dual variables of the seam plaquettes
to zero, and $B_j$ shifts the dual variable of $p_j$, as without matter.
Equations~\eqref{eq:eleRefDual} and~\eqref{eq:magRefDual} therefore hold
unchanged, with the block states expanded in the
basis~\eqref{eq:dualmatter} of the blocks: the two merged states differ
only in the state of the seam plaquettes, $\pket{0}$ or $\pket{\tilde 0}$,
and the fermions of the two blocks remain uncorrelated in both.

The generators of the variational circuit of the main text are the terms
of the Hamiltonian. The additional terms of Eq.~\eqref{eq:hammatter} are
gauge invariant, so that the circuit remains in the physical sector. Since each block has a fixed fermion number, charge fluctuations
across the seam arise only from the hopping gates on the rungs.

\subsection{Modifications due to matter}
\label{sec:mattermod}

Apart from the dual basis (Sec.~\ref{sec:matterdual}), the matter
modifies the scheme in three respects. First, the magnetically
merged state is no longer exact at $\lambda=0$. The hopping term contains
only $Z_l$ and commutes with every $B_p$. At $\lambda=0$ the magnetic flux
is therefore still conserved, and in a sector of fixed magnetic flux the
fermions propagate freely in a static background. Consider first a ground
state with zero magnetic flux; the other case is treated below. The
magnetic merge then prepares the correct magnetic flux, but it leaves the fermions in the product
$\ket{\Omega_A'}\otimes\ket{\Omega_B'}$ of the fermionic ground states of
the two blocks, whereas the target has the fermionic ground state
$\ket{\Omega_{AB}'}$ of the merged lattice. The prime denotes the fermionic
part of a state in the gauge $Z_l=1$. Let $U_A$, $U_B$ and $U_{AB}$ be the
isometric matrices whose columns are the occupied orbitals of the blocks
$A$ and $B$ and of the merged lattice, so that
\begin{math}
  \ket{\Omega_{AB}'} = \prod_{k}\sum_v\left(U_{AB}\right)_{vk}c_v^\dagger
  \ketvacuum
\end{math}
and similarly for $\ket{\Omega_A'}$ and $\ket{\Omega_B'}$, where
$\ketvacuum$ is the vacuum of the fermionic modes. The fidelity of the
magnetically merged state at $\lambda=0$ is
\begin{equation}
  F_{\mathrm{mag}}(\lambda=0)
  = \left|\det\left[U_{AB}^{\dagger}(U_A\oplus U_B)\right]\right|^{2} .
  \label{eq:slater}
\end{equation}
For the fermions this is the bipartite fidelity~\cite{Dubail11a} discussed
in Sec.~\ref{sec:fidelity}: the overlap of the product of two block ground
states with the ground state of the whole system.
Proposition~\ref{M-prop:exact} therefore does not carry over to the theory
with matter: in general $F_{\mathrm{mag}}(\lambda=0)<1$. For gapped
fermions the fidelity decays exponentially with the seam length (area law,
Sec.~\ref{sec:mattertest}), and it reaches one only when the matter is
frozen, $t/m\to0$.

Second, zero magnetic flux on the seam need not be optimal for the
magnetically merged state. Proposition~\ref{prop:zeroflux} rests on a
property of the clock model~\eqref{eq:dualham} that the
Hamiltonian~\eqref{eq:dualhammatter} lacks: its off-diagonal elements are
not of one sign, because of the exchange signs of the fermions and the
phases of the dressed hopping. The Perron--Frobenius argument therefore
does not apply.

This is to be expected, since the magnetic flux of the ground state need
not vanish. The fermions contribute to the energy of a magnetic flux
sector. For a half-filled band on a bipartite lattice that is periodic in
one direction the fermionic energy is lowest at magnetic flux $\pi$ per
square plaquette~\cite{Lieb94a}, which competes with the magnetic term.
For odd $n$ the magnetic flux $\pi$ is not available.

If the ground state has a magnetic flux pattern $\beta^{*}\neq0$, the
rung shifts are therefore chosen to produce $\beta^{*}$ instead of zero on
the seam plaquettes. This adds an outcome-independent term to
Eq.~\eqref{M-eq:cj}, so that the corrected state still does not depend on
the outcome, for any $\lambda$. However, the blocks have to carry the
restriction of $\beta^{*}$, and here the two cases differ.

At $\lambda=0$ the blocks are prepared in the lowest states of the
magnetic flux sectors given by the restriction of $\beta^{*}$. These are
eigenstates of the block Hamiltonians, but not necessarily their ground
states. Equation~\eqref{eq:slater} then holds with the orbitals computed
in a gauge that realizes $\beta^{*}$, and the conclusions drawn above
for zero magnetic flux apply.

For $\lambda>0$ the magnetic flux is not conserved, and the magnetic flux
sectors do not exist. The blocks are then prepared in their ground states,
and the outcome depends on the magnetic flux that these ground states have
in the limit $\lambda\to0$. If it is the restriction of $\beta^{*}$, as
for the uniform pattern found at strong hopping in
Sec.~\ref{sec:mattertest}, the block ground states are connected
continuously to the block states used at $\lambda=0$, and the construction
carries over. If it is not, the block ground states
carry a different pattern, and in general no eigenstate of the block
Hamiltonians carries the restriction of $\beta^{*}$; the construction then
does not apply as it stands.

The pattern $\beta^{*}$ is not determined by the construction. At
$\lambda=0$ the energy of a magnetic flux sector is the magnetic energy
plus the energy of free fermions in that background, which is computed
classically in polynomial time for one sector; since the number of sectors
is $n^{N_p}$, the search has to be restricted to a few candidates, such as
the uniform patterns. For $\lambda>0$ the pattern $\beta^{*}$ only labels
a reference state. Two practical choices are
to infer the pattern from the blocks, by measuring $B_p$ in the interior
of the block ground states and continuing it across the seam, and to
prepare the merged state for a few candidates and select that of lowest
energy. Neither is guaranteed to yield the best reference state.

Third, the fermions have to be encoded. The encoding is relevant only on hardware composed of
qubits or qudits; on a processor with native fermionic modes it does not
arise. It is not specific to the merge. In a Jordan--Wigner encoding with
the vertices ordered column by column, block $A$ before block $B$, the
orderings of the blocks concatenate, and a hopping term on a rung carries
a string over at most $L_y$ modes, as do the horizontal hopping terms
inside the blocks. The merge adds no cost beyond that of the
two-dimensional Jordan--Wigner encoding itself, which grows with $L_y$.

A local alternative is the transformation of Zohar and
Cirac~\cite{Zohar18a}, which replaces the fermions by hard-core bosons by
means of the Gauss law. It requires that the gauge group contain $\Zt$ as
a normal subgroup whose nontrivial element acts as $-\id$ on the matter,
and it applies to the finite groups $\mathbb{Z}_{2N}$~\cite{Zohar18a}. For
even $n$ this element is $\omega^{n/2}=-1$, and the local fermion parity
is fixed by the gauge field through
\begin{equation}
  G_v^{\,n/2} = (-1)^{q_v} .
  \label{eq:parity}
\end{equation}
For odd $n$ no such element exists. The construction given in
Ref.~\cite{Zohar18a} for $SU(2N+1)$ can then be used: an auxiliary qubit
is added on each link, enters the hopping term, and obeys a $\Zt$ Gauss
law tied to the fermion parity and the constraint of zero magnetic flux on
every plaquette, without a Hamiltonian term of its own. For the merge this
auxiliary field is a $\Zt$ gauge field whose magnetic flux is conserved
and equal to zero. Its seam can be closed by the magnetic merge for
$n=2$: the auxiliary rungs are initialized in the state of zero electric
flux, the auxiliary seam plaquettes are measured, and the outcome is
corrected by rung shifts. By the argument of
Proposition~\ref{M-prop:correct} this is expected to impose the constraint
on the seam without disturbing the remainder of the lattice.

\subsection{Numerical test for \texorpdfstring{$\Zt$}{Z2}}
\label{sec:mattertest}

\begin{figure}[t]
\centering
\includegraphics[width=0.8\textwidth]{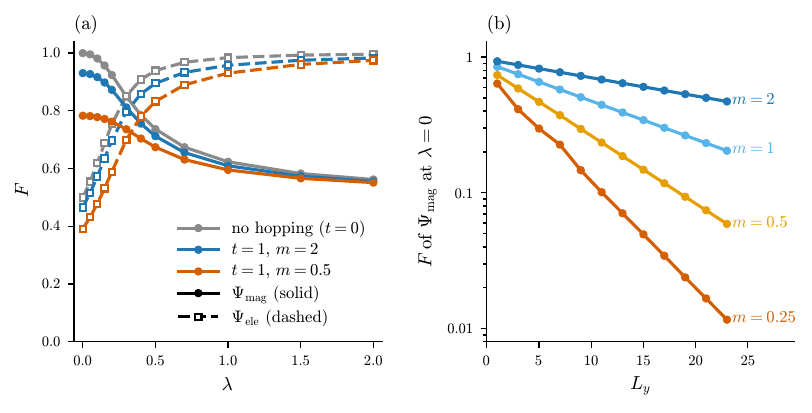}
\caption{Merged reference states for the $\Zt$ gauge theory with fermions
at half filling. (a) Fidelity of $\ket{\Psi_{\mathrm{mag}}}$ (solid lines)
and $\ket{\Psi_{\mathrm{ele}}}$ (dashed lines) with the ground state of a
ladder of $5\times1$ plaquettes, from exact diagonalization.
(b) Fidelity~\eqref{eq:slater} of $\ket{\Psi_{\mathrm{mag}}}$ at
$\lambda=0$ against the seam length, for blocks $8$ plaquettes long,
hopping $t=1$ and several masses $m$.}
\label{fig:matter}
\end{figure}

Here the statements of the preceding subsections are tested numerically
for $\Zt$ on small lattices.
The Hamiltonian~\eqref{eq:hammatter} is diagonalized exactly in
the physical sector at half filling, with the gauge part normalized as in
Eq.~\eqref{eq:Z2ham}. The lattice is a ladder of $5\times1$ plaquettes, merged from two ladders of $2\times1$
plaquettes at the same couplings. Figure~\ref{fig:matter}(a) shows the
fidelity of the two merged states with the ground state.

At $\lambda=0$ the ground state has zero magnetic flux on every plaquette
for the three parameter sets of Fig.~\ref{fig:matter}(a) (no hopping, and
$t=1$ with $m=2$ and $m=0.5$), as has $\ket{\Psi_{\mathrm{mag}}}$, and the
loss of fidelity is that of the fermions alone. The fidelity is $1$
without hopping and decreases as the mass is reduced, in agreement with
Eq.~\eqref{eq:slater} to ten digits; the same agreement holds on a lattice
of $3\times2$ plaquettes. In the confined phase the electric reference
state is also degraded by the matter, but to a lesser extent. The
fidelities of the two reference states cross between $\lambda=0.3$ and
$0.35$ in all three cases, so that the criterion~\eqref{M-eq:ref} for the
choice between them is unchanged on this lattice. A target with nonzero
magnetic flux appears only for strong hopping: at $\lambda=0$ and $m=0.5$
the sector of zero magnetic flux contains the ground state up to
$t\approx14$, beyond which a sector with magnetic flux $\pi$ in the two
end plaquettes is lower in energy, and from $t=15$ on the ground state has
magnetic flux $\pi$ in every plaquette.

The merge onto a nonzero pattern $\beta^{*}$ was tested in both cases. For
the uniform pattern ($t=20$, $m=0.5$) the restriction of $\beta^{*}$ is the
magnetic flux of the block ground states. The corrected state is the same
for both outcomes, and its fidelity at $\lambda=0$ is $0.81$, in agreement
with Eq.~\eqref{eq:slater}. At $\lambda=0.2$ the fidelity is $0.76$,
against $0.02$ for the merge onto zero magnetic flux and $0.52$ for the
electric merge. For the pattern with magnetic flux $\pi$ in the two end
plaquettes ($t=14$) the required block states are excited states of the
blocks; Eq.~\eqref{eq:slater} is again confirmed, with a fidelity of
$0.01$. Each of these block states is degenerate with its mirror image,
and for $\lambda>0$ the eigenstates of the block Hamiltonian are
superpositions of the two, so that no block eigenstate carries the pattern.

Figure~\ref{fig:matter}(b) shows Eq.~\eqref{eq:slater} for longer seams.
For gapped fermions the fidelity decays exponentially with the seam
length, with a rate that increases as the gap closes. The area law of
Sec.~\ref{sec:fidelity} therefore holds at $\lambda=0$.

For massless fermions, $m=0$, the fidelity depends irregularly on the seam
length. The hopping in the transverse direction then separates, the
transverse mode is conserved both in the blocks and in the merged lattice,
and the fidelity vanishes identically unless the number of occupied
orbitals agrees in every transverse channel. This condition fails for
most seam lengths: of the eight seam lengths up to $L_y=21$ without a zero
mode, the fidelity vanishes within numerical precision for six. A
merged reference state is therefore unsuitable for gapless matter without
a further step that adjusts the occupations.

\section{Merging fidelity}
\label{sec:fidelity}

The merge is useful only if the merged state is close to the ground state
of the merged lattice. This section quantifies the closeness by a fidelity
and shows that it is determined by the seam alone: it decays with the
length of the seam and does not depend on the size of the blocks. A
fixed-point reference state, in contrast, loses fidelity with every plaquette
of the lattice. This property is the justification of the scheme.

The fidelity is a natural measure of this closeness for divide-and-conquer
methods. It is the probability that a projection onto the ground state,
for instance by phase estimation, succeeds, so that a hierarchical
preparation is efficient if it is bounded from below at every
merge~\cite{Simon25a}. It also controls the convergence rate and the noise
sensitivity of subspace methods seeded with the product of the ground
states of subsystems (quantum folding)~\cite{Park26a}.

\subsection{Definition}

Let $\ket{\Omega_A}$, $\ket{\Omega_B}$ and $\ket{\Omega_{AB}}$ be the
ground states of the two blocks and of the merged lattice at the same
coupling $\lambda$, and let $\ket{\psi_A}=\ket{\Omega_A}$ and
$\ket{\psi_B}=\ket{\Omega_B}$ in Eq.~\eqref{M-eq:Psi0}. The merging
fidelity is
\begin{equation}
  F = \bigl|\langle\Omega_{AB}|\Psi\rangle\bigr|^{2},
  \label{eq:mergingfidelity}
\end{equation}
where $\ket{\Psi}$ is either the electrically merged state
$\ket{\Psi_{\mathrm{ele}}}$ or the magnetically merged state
$\ket{\Psi_{\mathrm{mag}}}$.

The merging fidelity~\eqref{eq:mergingfidelity} is to be distinguished from the
bipartite fidelity~\cite{Dubail11a}, also termed the fold fidelity in
Ref.~\cite{Park26a}, which is the overlap of the ground state of
$A\cup B$ with the product $\ket{\Omega_A}\otimes\ket{\Omega_B}$. In a
gauge theory this product is not a state of the merged lattice, because
the seam links are absent. The merge supplies them without leaving the
physical sector, in a state chosen according to the coupling,
Eq.~\eqref{M-eq:ref}. The merged state is therefore not a product of two
block states, and Eq.~\eqref{eq:mergingfidelity} is the gauge-theory counterpart
of the bipartite fidelity rather than an instance of it.

\subsection{The states in the dual basis}
\label{sec:dualstates}

The states are compared in the dual basis, in which the Hamiltonian is the
clock model~\eqref{eq:dualham} (Sec.~\ref{sec:dualbasis}). The fixed-point
states below, the ground states at $\lambda\to\infty$ and at $\lambda=0$
on the whole lattice, are products over the plaquette systems and not over
the links. Each block has $L_x\times L_y$ plaquettes, the seam is one column of $L_y$ plaquettes,
and the merged lattice has $(2L_x+1)\times L_y$ plaquettes; in the
notation of the main text, $L_y=L-1$. By Eq.~\eqref{M-eq:fluxvsdual} the
state $\pket{\tilde 0}_p$ of zero magnetic flux is the uniform
superposition of all states $\pket{m}_p$ of the plaquette $p$,
$\pket{\tilde 0}_p = n^{-1/2}\sum_{m\in\Zn}\pket{m}_p$. Four states are
compared.
\begin{itemize}
\item \emph{Fixed-point state of zero electric flux}: every plaquette in
  $\pket{0}_p$. This is the ground state for $\lambda\to\infty$.
\item \emph{Fixed-point state of zero magnetic flux}: every plaquette in
  $\pket{\tilde 0}_p$. This is the state $\ket{\Omega}$ of Eq.~\eqref{M-eq:loopgas},
  the ground state at $\lambda=0$. It is a product over the plaquettes but
  not over the links.
\item \emph{Electrically merged state},
  $\ket{\Psi_{\mathrm{ele}}}=\ket{\Omega_A}\otimes\pket{0}^{\otimes L_y}\otimes\ket{\Omega_B}$.
  Zero electric flux on the rungs forces all dual variables of the seam to
  zero.
\item \emph{Magnetically merged state},
  $\ket{\Psi_{\mathrm{mag}}}=\ket{\Omega_A}\otimes\pket{\tilde 0}^{\otimes L_y}\otimes\ket{\Omega_B}$.
  The projector $P_j(0)$ maps the dual variable of the seam plaquette
  $p_j$ to the shift-invariant state.
\end{itemize}
The two seams are thus the ground states of the seam column for
$\lambda\to\infty$ and for $\lambda=0$. Two consequences follow. First,
$F=1$ for $\ket{\Psi_{\mathrm{mag}}}$ at $\lambda=0$ and for
$\ket{\Psi_{\mathrm{ele}}}$ at $\lambda\to\infty$. Second, since the
overlap of $\pket{0}_p$ and $\pket{\tilde 0}_p$ is $n^{-1/2}$, a seam in
the state of the opposite limit reduces the fidelity by a factor of
approximately $n^{-L_y}$, irrespective of the quality of the blocks. The merged state therefore has to be chosen
according to the regime, Eq.~\eqref{M-eq:ref}.

\subsection{Expected scaling}

The merged state agrees with the target except within a few correlation
lengths $\xi$ of the seam. For $L_x\gg\xi$ one therefore expects an area
law in the seam length,
\begin{equation}
  -\ln F \simeq \alpha(\lambda)\,L_y + c(\lambda),
  \label{eq:arealaw}
\end{equation}
with a rate $\alpha$ and an offset $c$ that do not depend on $L_x$. The
fidelity per seam plaquette is
\begin{equation}
  f = e^{-\alpha}.
\end{equation}
A fixed-point state deviates from the target on every plaquette, so that its
fidelity is expected to decay with the size of the whole lattice.

For the bipartite fidelity an area law of this form was argued by Dubail
and St\'ephan~\cite{Dubail11a}: written as a ratio of partition functions
in $d+1$ dimensions, the bulk and surface free energies cancel and a term
proportional to the area of the cut between the two subsystems remains.
The same argument is expected to apply to the merged state, in which the
seam takes the place of the cut and changes only the boundary condition
there.

In one dimension the seam reduces to a point, as does the cut of a chain.
The bipartite fidelity of a chain saturates at a constant in a gapped
phase and decays as a power law in a gapless
phase~\cite{Park26a,Dubail11a}. Equation~\eqref{eq:arealaw} is the
analogue of the gapped case for an extended seam: the saturation in the
block size remains, and the constant becomes an exponential in the seam
length.

\subsection{Numerical results}

\begin{figure}[t]
\centering
\includegraphics[width=\textwidth]{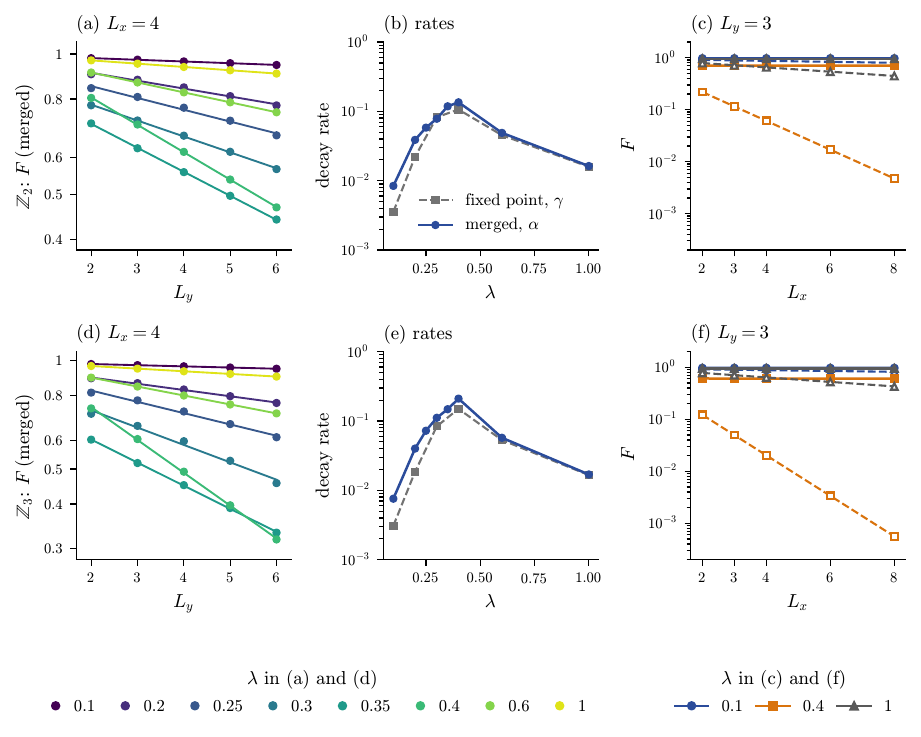}
\caption{Merging fidelity for $\Zt$ (top) and $\mathbb{Z}_3$ (bottom).
(a,d) Fidelity of the merged state against the seam length $L_y$ at block
length $L_x=4$; lines are fits of Eq.~\eqref{eq:arealaw}. (b,e) Decay rate
$\alpha$ of the merged state per seam plaquette, and decay rate $\gamma$ of
the fixed-point state per added plaquette when $L_x$ grows at $L_y=3$. (c,f)
Fidelity against the block length $L_x$ at $L_y=3$ for the merged state
(filled symbols, solid lines) and the fixed-point state (open symbols, dashed
lines), at $\lambda=0.1$ (circles), $0.4$ (squares) and $1$ (triangles).}
\label{fig:fidelity}
\end{figure}

The fidelities were computed for $\Zt$ and $\mathbb{Z}_3$ at several
couplings $0.1\le\lambda\le1$ and for several block lengths $L_x$ and seam
lengths $L_y$. At each coupling the merged state and the fixed-point
state denote the better of the respective two states on the largest
lattice. Figure~\ref{fig:fidelity} summarizes the results.

The calculation uses the dual basis, in which the gauge theory on $(2L_x+1)\times L_y$ plaquettes is
the clock model~\eqref{eq:dualham} with one $n$-level site per plaquette.
The ground states of the blocks and of the merged lattice are obtained by
the two-site density-matrix renormalization group (DMRG) with the TeNPy
library~\cite{Hauschild18a}, with the sites ordered column by column in a
matrix-product state. The bond dimension is at most $64$, and the
truncation error does not exceed $2\times10^{-6}$.

The merged state is assembled as a matrix-product state from the tensors
of the block ground state, $L_y$ product tensors for the seam column, and
the block tensors again, joined by bonds of dimension one. The fidelity is
the squared overlap of this state with the ground state of the merged
lattice. The fidelities of the two fixed-point states are computed in the same
way.

The method was validated against exact diagonalization on small lattices,
where the fidelities agree to six digits, and against calculations with
larger bond dimensions at selected points near the transition, which are
consistent with the main scan.

The merged state obeys the area law: the fits of
Eq.~\eqref{eq:arealaw} describe the data at all couplings
[Fig.~\ref{fig:fidelity}(a,d)], and the fidelity shows no systematic
dependence on the block length [Fig.~\ref{fig:fidelity}(c,f)]. The
merging fidelity thus depends on the seam length only: it is $f^{L_y}$ up
to a factor of order one, irrespective of the size of the blocks. Blocks
can therefore be enlarged, or merged hierarchically~\cite{Simon25a},
without loss from their interior.

This holds also near the transition, at $\lambda=0.35$ and $0.4$: $F$
shows no decay with the block length $L_x$, in contrast to the power-law
decay (orthogonality catastrophe) of the bipartite fidelity of critical
chains~\cite{Dubail11a,Park26a}. The reason is that the strips are gapped
at every coupling by their finite width. In the clock
model~\eqref{eq:dualham} the boundary links act as a field on the boundary
plaquettes, which breaks the $\Zn$ symmetry explicitly, so that a strip of
finite width is expected to have no transition of its own, and $F$
saturates once the blocks exceed the correlation length. A power-law decay
of $F$ with $L_x$ can therefore set in only when $L_x$ and $L_y$ grow
together at $\lambda_c$, a regime that the present data do not resolve.

For $\mathbb{Z}_3$ the linear form is less accurate at $\lambda=0.25$ and
$0.3$ [Fig.~\ref{fig:fidelity}(d)], where $-\ln F$ is convex in $L_y$, so
that the rate $\alpha$ at these two couplings is not converged in $L_y$.

The decay rate $\alpha$ of the merged state is small in both limits and largest at
$\lambda=0.35$ to $0.4$, where $f=0.87$ for $\Zt$ and $f=0.81$ for
$\mathbb{Z}_3$ [Fig.~\ref{fig:fidelity}(b,e)]. The better merged state changes
from the magnetic to the electric one between $\lambda=0.35$ and $0.4$ for
both groups. This interval contains the transition of the $\mathbb{Z}_3$
theory at $\lambda_c=0.375(3)$~\cite{Wu25a} and lies slightly above that
of the $\Zt$ theory at $\lambda_c\approx0.33$~\cite{Blote02a}. Near the
transition the seam is therefore the limiting factor: with the rates
fitted at $\lambda=0.4$, a seam of $L_y=20$ would give $F\approx0.07$ for
$\Zt$ and $F\approx0.02$ for $\mathbb{Z}_3$.

The fixed-point states, in contrast, do not obey an area law: their
fidelity decreases with the block length at every
coupling [Fig.~\ref{fig:fidelity}(c,f)], near the transition by more than
an order of magnitude between $L_x=2$ and $L_x=8$. For $\lambda\ge0.3$ the
rate $\gamma$ per added plaquette is close to the rate $\alpha$ per seam
plaquette [Fig.~\ref{fig:fidelity}(b,e)]: the loss of fidelity that the merged
state incurs only on the seam is incurred by a fixed-point state on every
plaquette. At large $\lambda$ the decay follows the area of the lattice
(volume law). At small $\lambda$ it is dominated on these lattices by the
boundary: the boundary links act on the fixed-point state of zero magnetic
flux at first order in $\lambda$, whereas the bulk contributes at second
order. In either case the fidelity decays with
the size of the lattice.

The two kinds of reference state differ most where both the seam and the
blocks are large. On the largest lattice of the scan, $9\times6$ plaquettes
($L_x=4$, $L_y=6$), the merged state near the transition ($\lambda=0.35$
and $0.4$) has a fidelity between $0.3$ and $0.5$ for both groups, whereas
that of the better fixed-point state is at most $0.003$.

\subsection{Tilted reference state}
\label{sec:tilted}

\begin{figure}[t]
\centering
\includegraphics[width=0.8\textwidth]{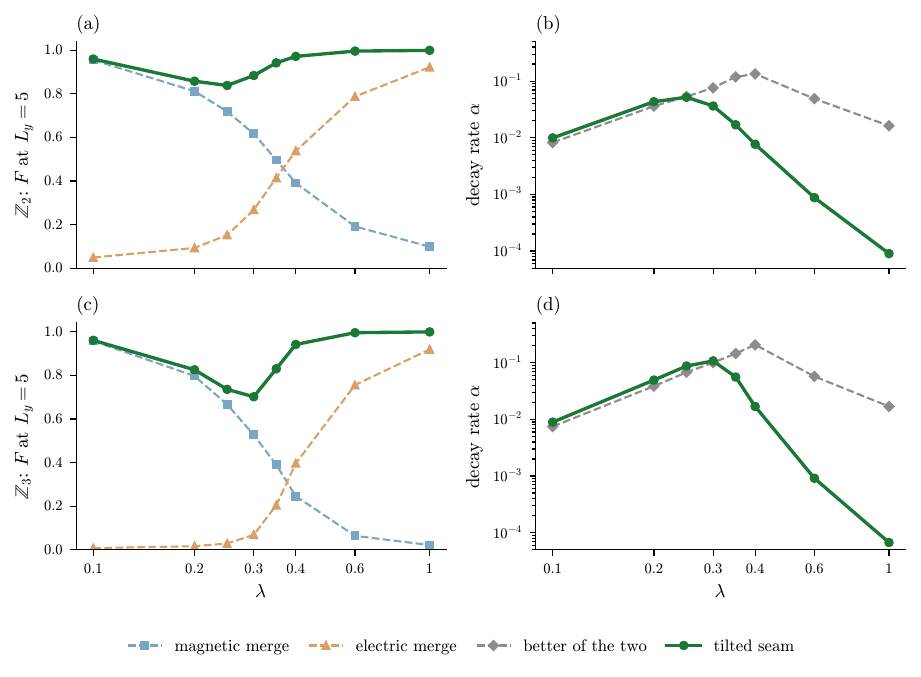}
\caption{Merging fidelity of the tilted reference
state~\eqref{eq:tiltedRef} for $\Zt$
(top) and $\mathbb{Z}_3$ (bottom) at block length $L_x=4$. (a,c) Fidelity
at seam length $L_y=5$ for the magnetically merged state, the electrically
merged state and the tilted seam with the optimal angle. (b,d) Decay rate
$\alpha$ per seam plaquette from fits of Eq.~\eqref{eq:arealaw} over
$L_y=2,\dots,5$, for the better of the two merged states and for the tilted
seam.}
\label{fig:tilted}
\end{figure}

The two merged states are the extremes of a one-parameter family, the
tilted reference state~\eqref{eq:tiltedRef}: the magnetically merged state
is the case $\theta=0$ and the electrically merged state the case
$\theta=\pi/2$. This subsection examines the fidelity of this state with
the two blocks in their ground states,
\begin{equation}
  \ket{\Psi_\theta}
  = \ket{\Omega_A}\otimes\pket{\theta}^{\otimes L_y}\otimes\ket{\Omega_B} .
\end{equation}
The state is prepared by a weak measurement of the seam plaquettes
followed by the correction of Proposition~\ref{M-prop:correct}, at constant
depth and independently of the outcome (Sec.~\ref{sec:weak}).

A seam with a definite but nonzero magnetic flux is not an improvement
(Proposition~\ref{prop:zeroflux}). The state~\eqref{eq:tilt} is instead a superposition
of flux patterns, with a weight that decreases with the number of nonzero
fluxes; in $\ket{\Psi_{\mathrm{ele}}}$ all patterns have equal weight.

The fidelity of $\ket{\Psi_\theta}$ was computed by the method described
above for $\Zt$ and for $\mathbb{Z}_3$ at block length $L_x=4$. The angle
$\theta$ is the same for all seam plaquettes and is chosen to maximize the
fidelity. The rates are fits of Eq.~\eqref{eq:arealaw} over
$L_y=2,\dots,5$ for both the tilted seam and the better of the two merged
states. The linear form~\eqref{eq:arealaw} is less accurate for the
tilted seam at $\lambda=0.25$ and $0.3$, and the optimal angle depends on
the seam length, so that the rates there are not converged in $L_y$. The
results are shown in Fig.~\ref{fig:tilted}.

For $\lambda\ge0.35$ the tilted seam raises the fidelity per seam
plaquette substantially, at $\lambda=0.4$ from $0.87$ to $0.99$ for $\Zt$
and from $0.81$ to $0.98$ for $\mathbb{Z}_3$. For $\lambda\le0.25$ the
fidelity is higher at every seam length studied, but the decay rate is not
reduced, so that the coupling at which the seam limits the fidelity most
moves from the transition into the deconfined phase. These results suggest
the following interpretation. In the confined phase
the seam of the ground state is close to a product state, which the
tilt~\eqref{eq:tilt} reproduces. In the deconfined phase the magnetic
fluxes of the seam are correlated with those of the blocks, which no
product state of the seam captures; this requires entangling gates, as in
the seam layer of Sec.~\ref{sec:seamlayer}.

\section{Numerical comparison of variational circuits}
\label{sec:vqenum}

This section gives the details of the numerical comparison of the
variational states: $K$ full layers on the merged reference state,
Eq.~\eqref{M-eq:vqestate}, the same layers on a fixed-point reference state
(the state of zero electric flux on all links or the state $\ket{\Omega}$
of Eq.~\eqref{M-eq:loopgas} on the whole lattice), and the merged
reference state with a seam layer, Eq.~\eqref{eq:seamstate}. In all
simulations of this section the blocks of the merged reference state are
in their exact ground states, and the variational parameters are optimized
by the L-BFGS-B algorithm~\cite{Byrd95a,Zhu97a} with exact gradients,
limited to $200$ iterations, from a single initial point with small random
values.

\subsection{Seam layer}
\label{sec:seamlayer}

The full layers can be preceded by a \emph{seam layer}. It is the
layer~\eqref{M-eq:layer} restricted to the seam plaquettes and their
links,
\begin{equation}
  W_{\mathrm{seam}} = W\bigl(\theta^{(0)},\phi^{(0)};\mathcal{L}_{\mathrm{seam}},
  \mathcal{P}_{\mathrm{seam}}\bigr),
  \label{eq:seamlayer}
\end{equation}
where $\mathcal{L}_{\mathrm{seam}}$ contains the rungs $r_j$ and the boundary links
$a_j$ and $b_j$, and $\mathcal{P}_{\mathrm{seam}}$ the $L-1$ seam plaquettes. The
variational state is then
\begin{equation}
  \ket{\Psi_{\mathrm{seam}}(\theta,\phi)} = W_K\cdots W_1\,W_{\mathrm{seam}}
  \ket{\Psi_{\mathrm{ref}}} .
  \label{eq:seamstate}
\end{equation}
The merge leaves the seam in a fixed product state, which the seam layer
adjusts to the coupling. It is the $\Zn$ counterpart of the stitching
layer of Ref.~\cite{Ciavarella22a} and has $4L-3$ angles, a number that
does not depend on the size of the blocks. The boundary links are
essential: a layer on the rungs and the seam plaquettes alone acts only on
the dual variables of the seam plaquettes and creates no correlation
between the seam and the blocks. A circuit restricted to the seam cannot
replace the full layers, however. In a test with all gates restricted to
the seam plaquettes and their links, the fidelity saturated at $0.995$ in
the deconfined phase and at about $0.97$ near the transition.

\subsection{Dependence on the number of layers}
\label{sec:vqetests}

\begin{figure}[t]
\centering
\includegraphics[width=\textwidth]{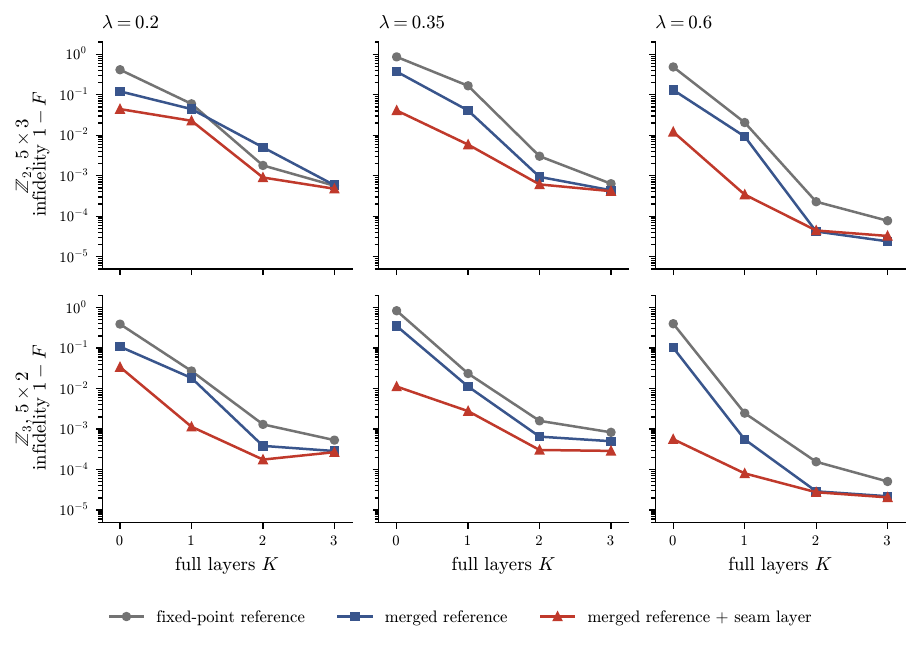}
\caption{Infidelity $1-F$ with the exact ground state after at most $200$
optimizer iterations against the number $K$ of full layers, for the fixed-point
reference state, the merged reference state, and the merged reference state
with the seam layer, Eq.~\eqref{eq:seamstate}. Each point is the lower
value of the electric and the magnetic reference state. At $K=0$ the points
show the reference state itself, after the seam layer for the third curve.}
\label{fig:vqe}
\end{figure}

The states were compared by exact state-vector simulation in the dual
basis, for $\Zt$ on $5\times3$ plaquettes and $\mathbb{Z}_3$ on $5\times2$
plaquettes with blocks two plaquettes long, at $\lambda=0.2$, $0.35$ and
$0.6$. Each case was computed with the
electric and with the magnetic reference state, and
Fig.~\ref{fig:vqe} shows the better of the two.

Three qualitative features emerge. First, the merged reference state is
closer to the ground state than the fixed-point state, by a factor of two
to four in the infidelity, and it retains the lower infidelity with full
layers in $16$ of the $18$ cases. The gain decreases with the number of
layers, as expected on these lattices: they are five plaquettes long, and
three full layers connect any two columns, so that a fixed-point reference
state is no longer at a disadvantage at $K=3$. Second, the seam layer is
effective at low depth. With about a quarter of the angles of a full
layer, it lowers the infidelity by up to two orders of magnitude without
full layers and by up to a factor of about $30$ with one full layer,
whereas for $K\ge2$ its effect is within the scatter of the optimizer.
Third, the order of the sublayers matters: a single layer in the order
opposite to Eq.~\eqref{M-eq:layer} leaves the fidelity of both electric
reference states unchanged. For $\Zt$ and the fixed-point state of zero
electric flux this follows analytically: the electric sublayer acts
trivially, and the magnetic sublayer then rotates every dual variable
about the axis of $B_p$, which leaves the expectation value of $B_p$ at
zero. No optimization with $K\ge2$ converged within $200$ iterations, so
that the values for $K\ge2$ are limited by the optimizer as well as by the
circuit.

\subsection{Scaling with the block length}
\label{sec:vqelength}

\begin{figure}[t]
\centering
\includegraphics[width=\textwidth]{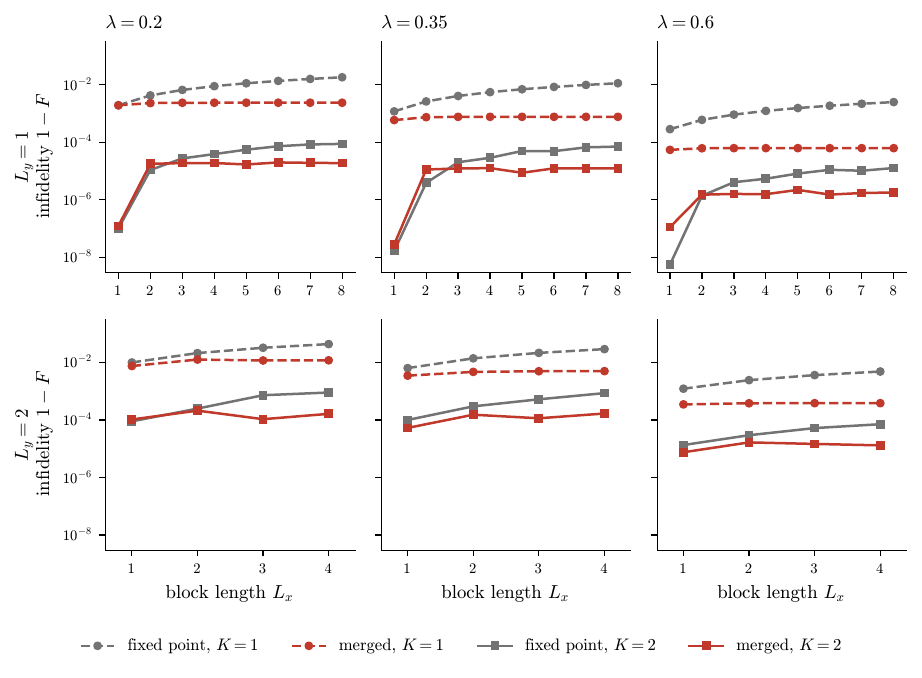}
\caption{Infidelity $1-F$ for $\Zt$ on $(2L_x+1)\times L_y$ plaquettes
against the block length $L_x$ at fixed seam length $L_y$, for $K=1$ and
$K=2$ full layers on the fixed-point and on the merged reference state, after
at most $200$ optimizer iterations. Dashed lines: $K=1$; solid lines:
$K=2$. Each point is the lower value of the electric and the magnetic
reference state. The curves for $K=1$ are those of
Fig.~\ref{M-fig:vqemain} of the main text.}
\label{fig:vqelength}
\end{figure}

The merging fidelity obeys an area law in the seam length, whereas a
fixed-point state loses fidelity with the whole lattice
(Sec.~\ref{sec:fidelity}). The merged reference state is therefore
expected to gain most when long blocks are joined along a short seam. This
was tested for $\Zt$ on $(2L_x+1)\times L_y$ plaquettes with the seam
length fixed at $L_y=1$ and $L_y=2$ and the block length $L_x$ increased,
up to $17\times1$ and $9\times2$ plaquettes, with the same optimizer and
couplings as above.

Figure~\ref{fig:vqelength} shows the infidelity against the block length
$L_x$. With one full layer the infidelity of the merged
state does not depend on the block length, whereas that of the fixed-point
state grows linearly with $L_x$: the error of the fixed-point state is
extensive, and that of the merged state is localized at the seam. The gain
of the merged state therefore grows with the block length; on the largest
lattices its infidelity is lower by a factor between $4$ and $40$,
depending on the coupling and the seam length. The same holds for $K=2$
and $K=3$ (not shown) with a later onset: the merged state has the lower infidelity
from $L_x=3$ on, although most of these optimizations had not converged
after $200$ iterations. The merged state also tends to converge faster,
reaching a given energy error in fewer iterations than the fixed-point
state in most cases.

The linear growth of the infidelity of the fixed-point state is the onset
of an exponential decay of the fidelity.
For every $K$ the fidelity of the fixed-point state follows
$F\propto e^{-\gamma_K L_x}$. Without layers the decay is visible as in
Fig.~\ref{fig:fidelity}(c,f). With one full layer the rate $\gamma_1$ is so
small that $\gamma_1L_x\ll1$ on these lattices and
$1-F\approx\gamma_1L_x$ up to a constant. The layers reduce the rate but do not remove the dependence
on the volume, and for blocks longer than $1/\gamma_K$ the gain of the
merged state grows exponentially.

\begin{figure}[t]
\centering
\includegraphics[width=\textwidth]{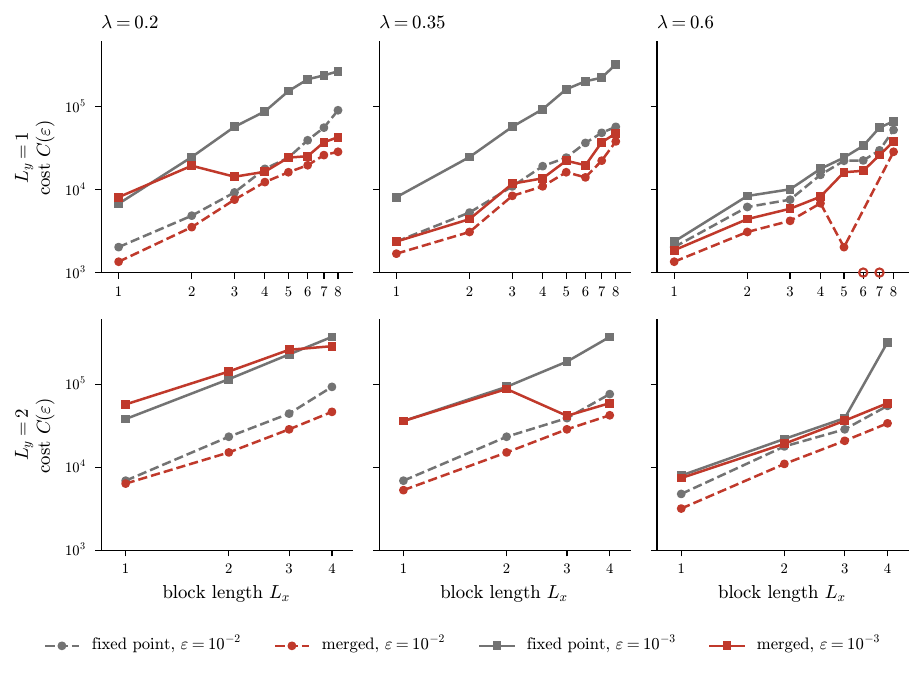}
\caption{Cost $C(\varepsilon)$ of Eq.~\eqref{eq:cost} for $\Zt$ on
$(2L_x+1)\times L_y$ plaquettes against the block length $L_x$, for the
fixed-point and the merged reference state. Dashed lines:
$\varepsilon=10^{-2}$; solid lines: $\varepsilon=10^{-3}$. Both axes are
logarithmic. Open
circles at the lower edge: for $L_y=1$, $\lambda=0.6$ and $L_x=6$ and $7$ the merged
reference state is within $\varepsilon=10^{-2}$ before any iteration, so
that the cost is zero.}
\label{fig:vqecost}
\end{figure}

As a quantitative measure of the computational effort of the variational
circuit, accuracy and convergence are combined in the cost of reaching a
given accuracy, and its scaling with $L_x$ is examined. Let $t_K(\varepsilon)$ be the number of optimizer iterations
after which the relative energy error is below $\varepsilon$ with $K$ full
layers, and $n_K$ the number of gates of that circuit. We define
\begin{equation}
  C(\varepsilon) := \min_{K\ge1}\; n_K^{2}\,t_K(\varepsilon) .
  \label{eq:cost}
\end{equation}
One factor $n_K$ is the number of gates per circuit execution. The other
is the number of angles, to which the number of circuit executions for a
gradient by the parameter-shift rule is proportional. A circuit that never
reaches $\varepsilon$ has infinite cost, so that $C$ accounts for the
required depth, the size of the circuit and the speed of convergence.
Since the two states have the same circuit, their costs differ through the
number of layers required and the number of iterations. The preparation
of the blocks, which the merged reference state presupposes, is included
neither in the depth nor in the cost. On the lattices of
Fig.~\ref{fig:vqe} the merged state has the lower cost for
$\varepsilon=10^{-2}$, by a factor of up to six, whereas for
$\varepsilon=10^{-3}$ the two costs are comparable.

As Fig.~\ref{fig:vqecost} shows, the cost~\eqref{eq:cost} grows with
$L_x$ as a power law for both states, because the number of gates of a
full layer is proportional to $L_x$ and the number of iterations changes little with
$L_x$. The gain in cost is therefore a factor and not a different power.
The factor is moderate, with a median of $1.7$, where both states require
the same number of layers. It is larger, between $3$ and $10$, where the
merged state requires one layer fewer, which is the case for
$\varepsilon=10^{-3}$ on most of the longer lattices at $\lambda=0.2$ and
$0.35$. The exponential decay of the fidelity of the fixed-point state
appears in the cost as steps: the fixed-point state requires a further
layer once its error, which grows with $L_x$, exceeds the target, whereas
the merged state does not.

Two questions are left open by these simulations. The first is the number
of layers required on lattices that are much longer than the number of
layers, which the lattices studied here do not reach. The second is the
performance with sampling noise, since the gradients used here are exact.

\end{document}